\pdfoutput=1
\documentclass[10pt, a4paper]{article}
\usepackage[utf8]{inputenc}
\usepackage[T1]{fontenc}
\usepackage{lmodern}
\usepackage[margin=1in]{geometry}
\usepackage{needspace}
\usepackage[american]{babel}
\usepackage{csquotes}
\usepackage{amsmath}
\usepackage{graphicx}
\usepackage[svgnames,table]{xcolor}
\usepackage{booktabs}
\usepackage{longtable}
\usepackage{pdflscape}
\usepackage{tabularx}
\usepackage{calc}
\usepackage{array}
\usepackage{multirow}
\usepackage{caption}
\usepackage{capt-of}
\usepackage{enumitem}
\usepackage{microtype}
\usepackage{setspace}
\usepackage{parskip}
\usepackage{url}
\usepackage{CJKutf8}
\usepackage{hyperref}
\usepackage{tcolorbox}
\tcbuselibrary{breakable,skins}
\usepackage{tikz}
\usepackage{float}
\usepackage{colortbl}
\usetikzlibrary{calc, arrows.meta, positioning, fit}
\usepackage[style=apa, backend=biber, doi=true, url=true, uniquelist=minyear]{biblatex}
\DeclareFieldFormat{apacase}{#1}
\hypersetup{
colorlinks=true, breaklinks=true, linkcolor=blue, citecolor=blue, urlcolor=blue, pdftitle={Unlocking AI Usage Data for Labor Market Research: Design Choices and Tradeoffs}, pdfauthor={Matthew Sharp, Ole Teutloff, Bharat Chandar, Mateo Petel, Rishi Bommasani}, pdfkeywords={artificial intelligence; frontier AI; usage data; AI adoption; labor markets; tasks and occupations; reporting standards; controlled data access}
}
\definecolor{FigBoxFill}{RGB}{240,240,253}
\definecolor{FigHlFill}{RGB}{208,208,252}
\definecolor{FigHlLine}{RGB}{128,128,250}
\definecolor{FigTa}{RGB}{240,240,255}
\definecolor{FigTb}{RGB}{230,230,252}
\definecolor{FigTc}{RGB}{222,222,250}
\definecolor{FigTd}{RGB}{212,212,252}
\definecolor{FigTe}{RGB}{200,200,250}
\definecolor{FigTf}{RGB}{188,188,248}
\newcommand{\figsrc}[1]{{\color{black!70}\itshape #1}}
\newcommand{\figtwonote}[1]{{\color{black!70}\itshape\small #1}}
\newcommand{\figtwohead}[1]{{\color{black!70}\bfseries\small #1}}
\newcommand{\figtwotier}[3]{\textbf{\large #1}\hfill{\color{black!70}\itshape\small #2}\\[4pt]#3}
\usepackage{afterpage}
\def\tabletitlesplit#1: #2\relax{{\bfseries\color{PaperBlueDark}#1:} #2}
\newcommand{\tabletitle}[1]{\parbox[b]{\linewidth}{\raggedright\tabletitlesplit#1\relax\par\vspace{5pt}}}
\newcommand{\tabletitlecont}[1]{\parbox[b]{\linewidth}{\raggedright\normalsize\itshape\color{PaperBlueDark}#1\par\vspace{5pt}}}
\newcommand{\tabtop}{\arrayrulecolor{PaperBlueDark}\specialrule{0.9pt}{0pt}{0pt}\arrayrulecolor{PaperRule}}
\newcommand{\tabmid}{\arrayrulecolor{PaperBlueDark}\specialrule{0.5pt}{0pt}{0pt}\arrayrulecolor{PaperRule}}
\newcommand{\tabbottom}{\arrayrulecolor{PaperBlueDark}\specialrule{0.9pt}{0pt}{0pt}\arrayrulecolor{PaperRule}}
\newcommand{\tabsep}{\specialrule{0.3pt}{0pt}{0pt}}
\hypersetup{linkcolor=PaperBlueDark, citecolor=PaperBlueDark, urlcolor=PaperBlueDark}
\DeclareCaptionFont{paperblue}{\color{PaperBlueDark}}
\usepackage{etoolbox}
\pretocmd{\section}{\Needspace{7\baselineskip}}{}{}
\pretocmd{\subsection}{\Needspace{5\baselineskip}}{}{}
\pretocmd{\subsubsection}{\Needspace{4\baselineskip}}{}{}
\definecolor{PaperBlue}{HTML}{2F5597}
\definecolor{PaperBlueDark}{HTML}{1F3E6D}
\definecolor{PaperBlueLight}{HTML}{F2F6FC}
\definecolor{PaperBlueLighter}{HTML}{F8FBFF}
\definecolor{PaperRule}{HTML}{A9BBD3}
\definecolor{TableHeader}{HTML}{E5EEF8}
\definecolor{TableAlt}{HTML}{FAFCFF}
\renewcommand{\arraystretch}{1.18}
\arrayrulecolor{PaperRule}

\newcommand{\boxpoint}[1]{\par\smallskip\noindent{\bfseries\color{PaperBlueDark}#1}\quad}
\newtcolorbox{paperbox}[2][]{%
  enhanced,
  breakable,
  colback=PaperBlueLighter,
  colframe=PaperBlue,
  coltitle=white,
  fonttitle=\bfseries,
  boxed title style={colback=PaperBlue, colframe=PaperBlue, sharp corners, rounded corners=northwest, rounded corners=northeast},
  attach boxed title to top left={xshift=0.8em, yshift=-2mm},
  top=12pt,
  bottom=8pt,
  left=8pt,
  right=8pt,
  boxrule=0.5pt,
  borderline west={2.5pt}{0pt}{PaperBlueDark},
  arc=2pt,
  before upper={\setlength{\parskip}{4pt plus 1pt}},
  title={#2},
  #1
}
\newcolumntype{L}[1]{>{\raggedright\arraybackslash}p{#1}}
\newcommand{\affiliations}{%
  {\footnotesize
  \begin{tabular}[t]{@{}c@{}}
    \mbox{\textsuperscript{1}Oxford Martin AI Governance Initiative} \quad
    \mbox{\textsuperscript{2}Centre for Technology and Society, University of Oxford} \\[2pt]
    \mbox{\textsuperscript{3}Oxford Internet Institute} \quad
    \mbox{\textsuperscript{4}Copenhagen Center for Social Data Science} \\[2pt]
    \mbox{\textsuperscript{5}Stanford Digital Economy Lab} \quad
    \mbox{\textsuperscript{6}Centre for the Governance of AI} \\[2pt]
    \mbox{\textsuperscript{7}Stanford University} \quad
    \mbox{\textsuperscript{8}Stanford Institute for Human-Centered Artificial Intelligence}
  \end{tabular}}%
}
\begin{document}
\onehalfspacing
\title{Unlocking AI Usage Data for Labor Market Research:\\Design Choices and Tradeoffs}
\author{%
  Matthew Sharp\textsuperscript{1,2}\thanks{Lead and corresponding author: \texttt{matthew.sharp@oxfordmartin.ox.ac.uk}. Thanks to Sam Manning, Julian Jacobs, Fabian Stephany, and Timm Teubner for helpful comments.} \quad
  Ole Teutloff\textsuperscript{3,4} \quad
  Bharat Chandar\textsuperscript{5,6} \\[0.4em]
  Mateo Petel\textsuperscript{7} \quad
  Rishi Bommasani\textsuperscript{8} \\[0.9em]
  \affiliations
}
\date{December 22, 2026}
\maketitle
\thispagestyle{empty}
\begin{abstract}
\noindent
Governments are under pressure to set policy on AI and jobs, as frontier AI use has grown rapidly in the few years since these systems became widely available. Anthropic, OpenAI, Microsoft, and Google have begun analyzing and publishing findings from usage data: records of users' interactions with AI systems. Combined with information on users' occupations, these data could shed light on which tasks within occupations are performed with AI and how that is changing, what new forms of work are emerging, and how often people use AI for tasks outside their own occupation. Our review finds these studies promising but identifies eight limitations that restrict their usefulness for policy, most notably the lack of comparability across platforms and the inability to combine their statistics. Two are mainly reporting problems, which wider reporting under a common standard could largely address, and six are mainly measurement problems, which a standard could only contain: progress on them requires further research and external data. The proposed framework has two tiers. The first would establish common definitions and classification methods for public reporting on AI adoption and use, allowing comparisons across developers. The second would give accredited researchers access to more detailed tables and enable usage data to be linked to other sources, including job postings, official statistics, and confidential employment records. We then consider the potential roles of developers, cloud intermediaries, statistical agencies, and international organizations, as well as the safeguards needed for evidence produced by commercial actors. The World Bank, the IMF, the OECD, and technology companies are now developing a Global AI Adoption Index, and the framework also indicates what the Index would need to collect to serve labor market research.

\end{abstract}
\thispagestyle{empty}
\newpage
\begingroup
\singlespacing
\hypersetup{linkcolor=black}
\tableofcontents
\thispagestyle{empty}
\endgroup
\newpage
\pagenumbering{arabic}
\setcounter{page}{1}
\section{Introduction}\label{introduction}

Frontier AI products such as ChatGPT, Gemini, Copilot, and Claude now have more than a billion monthly active users.\footnote{Alphabet reported in October 2026 that the Gemini app alone had more than one billion monthly active users \parencite{Pichai2026}. Active users are accounts rather than people (Section~\ref{reporting-unit-and-activity-measures}).} Researchers have estimated which tasks AI could perform \parencite{Eloundou2024}, surveyed who is using it \parencite{Bick2026,bonney2026microstructure}, and investigated whether it has affected employment and earnings \parencite{BrynjolfssonChandarChen2026,Gimbel2025,HosseiniMaasoumLichtinger2026,humlum2026stillwaters}. Until recently, much less was known about what people actually use AI for, since capability does not imply use and surveys have mostly recorded use only in broad categories.

Direct evidence on use has now been published at scale by Anthropic, OpenAI, Microsoft, and Google, which have released analyses of their own usage data. Each developer has taken user interactions with its AI systems and, using privacy-preserving methods, classified the tasks people use the technology for; the programs that publish repeatedly also track how that use changes over time. Usage data offer the potential for more up-to-date and more detailed evidence than traditional sources provide: a direct, high-frequency record of how people interact with AI.

These data could help answer several policy-relevant labor economics questions: Which tasks within an occupation are being performed with AI, and how quickly is that changing? Are new kinds of work appearing that are not yet cataloged in existing taxonomies? How often do people use AI for tasks outside their own occupation, and does it enable them to do work they could not do before? The answers to these questions could inform the collection of labor market statistics, the content of educational programs, and decisions about which workers need further training or help adjusting to changes in the labor market.

Governments want data that can answer these questions. The White House AI Action Plan (July 2025) proposes an AI Workforce Research Hub at the Department of Labor (DOL) to produce recurring analyses of AI's labor market impact, and asks the Bureau of Labor Statistics and Census Bureau to study those effects with the data they already collect \parencite{WhiteHouse2025}. The DOL and the White House launched the Hub in December 2026 as the SI Workforce Hub, using the administration's term for AI, ``super intelligence.'' Anthropic, Google, Microsoft, and OpenAI have said they will share data or findings on usage with it, as have Meta and SpaceXSI (formerly xAI), but each describes something different and none mentions common definitions \parencite{USDOLHub2026}. In the United Kingdom, the government has established the AI Economics Institute to build the evidence base on AI's economic effects \parencite{HMTreasuryDSIT2026}.

Under the New Delhi Frontier AI Impact Commitments (February 2026; hereafter the Delhi commitments), major AI developers\footnote{The 13 signatories listed on February 23, 2026 were Amazon, Anthropic, BharatGen, Cohere, Google, Gnani.ai, G42, Meta, Microsoft, Mistral AI, OpenAI, Sarvam AI, and Soket \parencite{IndiaAI2026}.} agreed to publish statistical insights derived from anonymized, aggregated, and taxonomized usage data, directly or through contributions to international efforts, to support policymaking on the future of work \parencite{IndiaAI2026}. These are due by the next international AI summit, scheduled for Geneva in June 2027. The Delhi commitments were the first international commitments specifically focused on usage data. An international effort of the kind the commitments mention is now forming: the World Bank, the International Monetary Fund (IMF), the Organisation for Economic Co-operation and Development (OECD), and technology companies including Anthropic, Google, Microsoft, and OpenAI are developing a Global AI Adoption Index \parencite{LSE2026GlobalForum}. Low- and middle-income countries often lack official statistics on AI use and could benefit particularly from such an index.

Researchers have also called for better evidence. In July 2026, more than 200 economists and AI scholars signed an open statement calling for more research into how AI is changing the economy and the institutions needed to shape that change \parencite{wemustactnow2026}. Some have called specifically for developers to share usage data under common standards \parencite{Goldschlag2026,MakridisBrynjolfsson2026,Manning2025}.

Existing analyses do not yet meet these needs. They have eight limitations, of which two are mainly related to reporting. In some cases, developers publish no analyses of their usage data, and much enterprise and cloud-hosted usage also goes unreported. Where figures are published, they cannot yet be compared directly across developers, and most lack the totals needed to combine them. Both problems could largely be addressed by wider reporting under a common standard. The other six are mainly measurement problems, which a standard can help address but cannot resolve alone. These relate to how representative users are of the workforce, their occupations, whether usage is work-related, whether tasks are new, whether AI automates or augments a role, and how to measure agentic use, where AI undertakes several steps independently.

We make three contributions. First, we place usage data within the wider evidence base (Section~\ref{where-usage-data-fits-in-the-evidence-base}), review and compare the existing analyses by Anthropic, OpenAI, Microsoft, and Google, identify their shared limitations, and consider how to address them (Sections~\ref{existing-developer-analyses}--\ref{limitations-of-existing-analyses-and-open-measurement-challenges}). Second, we propose a tiered framework for standardized usage-data reporting: regular public releases of aggregated statistics at the national and, where feasible and safe, subnational level, and controlled access to more detailed data for accredited researchers (Section~\ref{from-usage-data-to-research-infrastructure}). The framework takes up questions that \textcite{Manning2025} identifies as open, including how usage should be sampled, mapped to tasks, and aggregated. The public releases would provide evidence on adoption as well as on what AI is used for, so the framework also indicates what the Global AI Adoption Index would need to collect to serve labor market research. Third, we outline potential roles for developers, intermediaries, statistical agencies, and international organizations, and discuss how to ensure that evidence drawn from commercially held data can be trusted (Section~\ref{a-framework-for-collaboration}). The framework would not replace the developers' own analyses, which remain the place where new methods and measures are tried, but should be seen as a complement to them.

We focus on making usage data more useful for labor market research, though we also consider non-work usage when this shifts work between households and paid workers. We limit the review to the analyses that these four developers have published of their own usage data; we know of no other frontier developer that has published any.\footnote{The review covers releases published up to December 15, 2026. It leaves out the studies of scientific research that Anthropic, OpenAI, and Google have published from their usage data \parencite{Codreanu2026,Hermle2026,Liao2026}, which examine how AI is used in research rather than its use across the labor market. It also leaves out studies by companies that are not frontier developers, such as those of OpenRouter and Perplexity \parencite{Aubakirova2026,Yang2025}.} By frontier AI we mean the most capable general-purpose models and the products built on them; where a source measures generative AI, we take it as a proxy for frontier AI.

\section{Where Usage Data Fits in the Evidence Base}\label{where-usage-data-fits-in-the-evidence-base}

\begin{figure}[htbp]
\centering
\resizebox{\linewidth}{!}{%
\begin{tikzpicture}[
  every node/.append style={execute at begin node={\hyphenpenalty=10000 \exhyphenpenalty=10000\relax}},
  stage/.style={draw=black!25, line width=0.6pt, rounded corners=4pt, fill=FigBoxFill,
                minimum width=4.05cm, minimum height=3.3cm, text width=3.8cm, align=center, inner sep=3pt},
  hl/.style={stage, draw=FigHlLine, line width=1.1pt, fill=FigHlFill}]
\node[stage] (a) at (0,0)
  {\textbf{Pre-deployment}\\[4pt] What AI \textit{can} do\\[4pt] \figsrc{Benchmarks,}\\ \figsrc{exposure scores}};
\node[stage, right=0.5cm of a] (b)
  {\textbf{Adoption}\\[4pt] Who is using AI\\[4pt] \figsrc{Firm and}\\ \figsrc{individual surveys}};
\node[hl, right=0.5cm of b] (c)
  {\textbf{Usage}\\[4pt] How AI is\\ being applied\\[4pt] \figsrc{Developer-side}\\ \figsrc{usage data}};
\node[stage, right=0.5cm of c] (d)
  {\textbf{Downstream}\\ \textbf{impacts}\\[4pt] Outcomes\\ following adoption\\[4pt] \figsrc{Macro econometrics,}\\ \figsrc{field experiments}};
\draw[-{Stealth[length=7pt,width=6pt]}, black!25, line width=0.9pt]
  ($(a.south west)+(0,-0.5)$) -- ($(d.south east)+(0,-0.5)$);
\node[anchor=north] (lab) at ($(a.south west)!0.5!(d.south east)+(0,-0.62)$)
  {\color{black!70}\itshape the technology's path, from capability to consequence};
\node[draw=black!25, line width=0.6pt, rounded corners=4pt, fill=black!4, text width=15.4cm,
      align=center, inner sep=7pt, anchor=north] at ($(lab.south)+(0,-0.45)$)
  {\textbf{Other vantage points}\quad Telemetry, payment-flow data from corporate spending,\\
   and job postings observe adoption or usage indirectly and cut across multiple stages.};
\end{tikzpicture}}
\caption{Evidence sources on frontier AI in the economy. The four primary sources are observation points along the technology's path from capability to consequence. Usage, highlighted, is the focus of this paper.}
\label{fig:evidence-sources}
\end{figure}
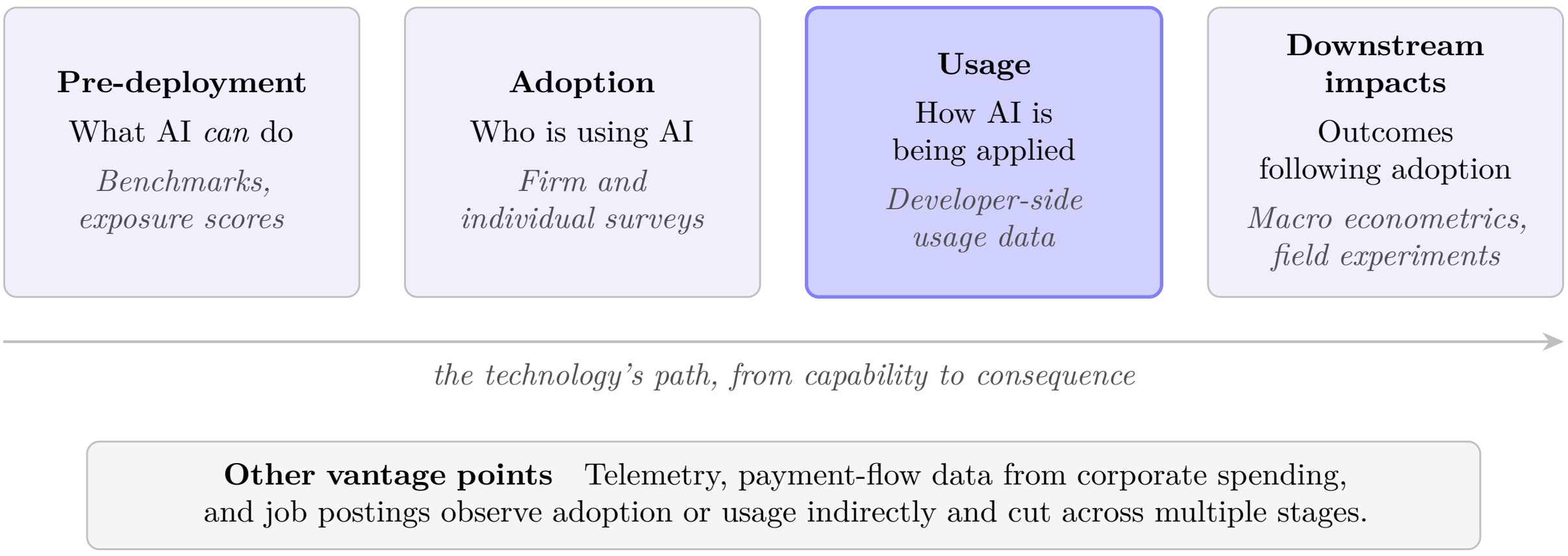

Evidence on how frontier AI is affecting the labor market comes from several sources. Figure~\ref{fig:evidence-sources} shows how these sources fit together.

\textbf{Pre-deployment: benchmarks and exposure studies.} Benchmarks measure what frontier AI systems can do on professional tasks. Existing evaluations cover medical examinations \parencite{Nori2023,Singhal2023}, legal work \parencite{Katz2024GPT4Bar}, code generation \parencite{Chen2021}, freelance software engineering \parencite{Miserendino2025}, and economically valuable work more broadly \parencite{Patwardhan2026}.

Exposure studies estimate how much of an occupation's work AI could perform or how much time it might save. In \textcite{Eloundou2024}, human annotators and GPT-4 rate, against a time-saving rubric, the tasks listed for each occupation in O*NET, the US Department of Labor's Occupational Information Network. Other approaches measure the overlap between patent text and task descriptions \parencite{Webb2020} or use a rubric to assess tasks' suitability for machine learning \parencite{BrynjolfssonMitchell2017}. \textcite{wan2026econevals} offer simulation-based estimates that model how time savings on a task would actually be achieved.

The advantage of exposure analyses is that they do not have to wait for adoption, though exposure implies neither adoption nor displacement: recent work has modeled the cost of automating exposed tasks \parencite{Svanberg2026} and the social, legal, and technical factors that make AI a complement rather than a substitute \parencite{Pizzinelli2023}.

\textbf{Adoption: who is using AI.} Firm surveys ask questions on whether organizations are using AI in their operations, and, where possible, how they are using it. The US Census Bureau's Business Trends and Outlook Survey (BTOS) is one example: its nationally representative estimates are published every two weeks, with periodic AI supplements that cover functional deployment and the integration of AI into worker tasks \parencite{Bonney2024,bonney2026microstructure}. Another example is the survey of \textcite{yotzov_firm_2026}, which asks nearly 9,000 executives in up to seven countries about AI adoption and its effects on jobs and productivity in successive winter and summer waves; the UK's Business Insights and Conditions Survey (BICS) plays a similar role \parencite{ons2026_bics_apr2}.

A firm survey can ask the same respondent about both AI use and employment, which links the two within one organization. In the 2026 BTOS supplement, for example, 66 percent of firms in which AI affects worker tasks use it only to augment tasks, while 2 percent of all AI-using firms report that AI reduced their total employment \parencite{bonney2026microstructure}. However, the within-firm linkage that firm surveys provide remains relatively coarse. Even the BTOS supplement, which asks about worker tasks, has firms select from a list of nine task types those for which employees use generative AI, and asks only whether the number of tasks taken over by AI was small, moderate, or large \parencite{bonney2026microstructure}. Moreover, many surveys ask respondents to make a judgment call on whether a change in employment should be attributed to AI -- this is a causal assessment that few firm contacts are well placed to make.

Surveys of individuals ask about adoption and provide detailed demographic information. \textcite{Bick2026} produce one of the clearest within-country time series through the Real-Time Population Survey, a survey of US adults designed to mirror the Current Population Survey (CPS), which asks about generative AI use in repeated waves; the same team has since fielded coordinated waves covering the United States and six European countries \parencite{BickEurope2026}. \textcite{hartley2026labormarket} conduct a similar survey and report results across demographic groups and industries, with a cross-country comparison for 2025. The US surveys record intensity through days per week and hours of use; Bick et al. also ask users to estimate the time they saved and to select, from a list, the tasks AI helped with. A list of ten broad task types is far coarser than a task taxonomy, so these surveys are better at showing whether and how often people use AI than what they use it for. In four waves from August 2025 to May 2026, the Real-Time Population Survey went further: it showed each employed respondent the ten most important O*NET work activities of their occupation and asked which they regularly do with generative AI \parencite{BickSchumacher2026}.

There are other well-established limitations in survey-based measurements at both the firm and individual levels. Firm surveys often ask about ``AI'' in broad terms, grouping frontier AI together with machine-learning systems used in logistics, applicant tracking systems, and other established technologies, which inflates estimates of frontier AI adoption. A single firm contact is unlikely to have detailed knowledge of how intensively AI is being used across different teams \parencite{Bonney2024}. The accuracy of self-reporting is also an issue for individual workers, whose responses may be biased in either direction depending on how they perceive social expectations or signals from the organization \parencite{Allen2026MonitoringAI}.

\textbf{Usage: how AI is being used.} Usage data from frontier AI deployments capture the prompts and outputs exchanged between users and models, together with metadata such as timestamp, approximate geographic location, and account type. Two channels generate these data: individual users interacting with chatbots (Claude.ai, ChatGPT, Microsoft Copilot, the Gemini app), AI-integrated search (Google AI Mode), or agentic tools (Claude Code, Codex); and application programming interfaces (APIs), through which enterprises and software builders connect the models to their own products. The developers' published analyses draw mainly on consumer accounts, although a smaller set focuses on enterprise data.

Aggregated across millions of interactions, these data provide a detailed view of the tasks for which frontier AI is actually being used, including tasks outside the user's own occupation, at a scale that no survey can match. Usage data should also be seen as a complement to exposure measures, since comparing observed use with predicted exposure shows which anticipated applications of AI appear in observed use and which do not. Usage records do not, however, directly provide information on the task being performed: as \hyperref[box:1]{Box~1} illustrates, this can only be inferred using classifiers. All four developers have used language models as classifiers, prompting them to label a conversation, a message, or a cluster of similar conversations.

The party that holds the data is not always the model developer: cloud intermediaries hold usage records for third-party models they serve. Microsoft Azure, for example, can observe use of Meta's Llama models on Azure, but not their use on other platforms.

\begin{paperbox}[label={box:conversation-data-point}, unbreakable, float=!tb, before upper={}]{Box 1: From Conversation to Data}
\phantomsection\label{box:1}%
\small
In this example, one conversation becomes one observation in a usage dataset; where a developer samples messages rather than conversations, it could become up to four (Section~\ref{comparability-across-platforms}). Some fields are recorded by the system; others are inferred from the exchange; and some facts lie outside the exchange, so the transcript records them only in part or not at all. The conversation is real; the labels in the second row are illustrative and are not the output of any developer's classifier.

\medskip
\noindent\colorbox{white}{\parbox{\dimexpr\linewidth-2\fboxsep\relax}{%
\textbf{\scriptsize THE CONVERSATION}\\[3pt]
\textbf{User:} \emph{``write an email, i input wrong data on the report''}\\[2pt]
\textbf{Assistant:} \emph{[drafts an email correcting the data]}\\[2pt]
\textbf{User:} ``\begin{CJK}{UTF8}{gbsn}你好\end{CJK}''\\[2pt]
\textbf{Assistant:} \emph{[replies with a greeting in Chinese]}\\[2pt]
\textbf{User:} \emph{``write an email to promise that i will submit report on Friday and once found exceedances, i will notify on whatsapp group or email''}\\[2pt]
\textbf{Assistant:} \emph{[drafts the email]}\\[2pt]
\textbf{User:} \emph{``write reply email for Please provide clarification on why there was a delay in notifying us of the in-situ parameter (DO) exceedance and why there was no follow-up action taken after the exceedance was recorded. [\ldots]''}\\[2pt]
\textbf{Assistant:} \emph{[drafts a reply that accepts responsibility and proposes three fixes]}\\[4pt]
{\footnotesize\emph{Source:} WildChat (\cite{Zhao2024WildChat}; ODC-BY license), a public set of conversations with a third-party chatbot, which offered online users free access to GPT-3.5 and GPT-4 in exchange for their opt-in consent. Conversation with GPT-3.5, July 5, 2023; the last request is cut short.}}}

\medskip
{\setstretch{1.1}\noindent\begin{tabularx}{\linewidth}{>{\raggedright\arraybackslash}p{0.19\linewidth}>{\raggedright\arraybackslash}p{0.32\linewidth}>{\raggedright\arraybackslash}X|}
\tabtop
\rowcolor{TableHeader}\textbf{Where it comes from} & \textbf{Fields} & \textbf{What this means for the statistics} \\
\tabmid
\textbf{Recorded by the system}\newline\emph{Observed} & Geography: Hong Kong (from IP address)\newline Timestamp: 2023-07-05, 10:34 UTC\newline Model: GPT-3.5 Turbo\newline Interface: chat & These fields depend only on the accuracy of the system logs and, for geography, of the IP lookup. \\
\tabsep
\textbf{Inferred by a classifier}\newline\emph{Dependent on classification} & Task: draft correspondence\newline O*NET task: Compose, type, and distribute meeting notes, routine correspondence, or reports\newline Occupation group associated with the task: Office and Administrative Support\newline Work or personal: work\newline Interaction mode: directive delegation & Each of these requires a classifier to interpret the text of the exchange. Here one task label, drafting correspondence, covers all three emails that the user asks for. Where a conversation contains unrelated requests, only one of them is recorded if the classifier assigns it a single task. \\
\tabsep
\textbf{Outside the exchange}\newline\emph{Recorded in part, or not at all} & Whether the user sent the emails as drafted or rewrote them\newline How long the task took in all\newline The user's actual occupation & At most, the conversation gives hints: the emails about a recorded exceedance suggest monitoring work, although the user never states an occupation. It does not show whether the emails were sent as drafted or how long the task took, which is one reason why usage data cannot on their own show whether AI substituted for the worker's labor or augmented it (Section~\ref{separating-augmentation-from-automation}). \\
\tabbottom
\end{tabularx}}
\end{paperbox}

\textbf{Downstream impacts: effects of AI adoption and usage.} Though observational studies can detect aggregate shifts, they are unable to easily separate AI from concurrent factors. So far, they provide no clear evidence of an economy-wide effect on employment, but they find relative declines for some groups, especially junior and young workers in firms and occupations that are using AI or exposed to it \parencite{BrynjolfssonChandarChen2026,ChandarKleinTeeselink2026,Gimbel2025,HosseiniMaasoumLichtinger2026,humlum2026stillwaters,klein_teeselink_generative_2025}. Researchers offer different explanations for the relative decline in employment of young workers in AI-exposed occupations: \textcite{IscenkoCurtoMillet2026} attribute it to monetary tightening, while \textcite{BrynjolfssonChandarChen2026} find that it persists when they control for exposure to interest-rate increases. Experiments and quasi-experiments, on the other hand, identify causal effects on productivity within fixed tasks. The documented gains span customer support, software engineering, and consulting, with clear heterogeneity by worker skill and by task \parencite{BrynjolfssonLiRaymond2025,DellAcqua2026,Peng2023}. However, these studies focus on workers performing specific tasks, so they cannot show whether firms respond to AI by shifting work between roles. \textcite{ChandarKleinTeeselink2026} come closer to this with employment data from 41 countries: at foreign affiliates of companies that adopt AI, the junior share of employment falls, mainly because senior employment grows. \textcite{delRioChanona2025} and \textcite{imas2026productivity} review the wider literature.

\textbf{Other vantage points.} Three additional data sources are useful for labor market research. The first is telemetry-based measurement, which tracks visits to AI services across the software stack. Microsoft's AI Diffusion reports, for example, use Microsoft telemetry to estimate adoption across more than 140 economies, capturing patterns of diffusion that are not observable by a single developer \parencite{MicrosoftAIDiffusion2026,Misra2025}. A second data source, payment-flow data, provides a firm-side perspective: for example, the Ramp AI Index tracks AI adoption and spending among US businesses by industry and firm size \parencite{RampAIIndex2026}. A third source, job-posting data, captures the demand side, with the AI-related roles and skills employers seek documented by Lightcast \parencite{StanfordAIIndex2026}.

This paper focuses on usage data, but understanding AI's effects on the labor market will also require comparing them with evidence from job postings, surveys, and firm data at similar levels of detail, often under controlled access (Section~\ref{controlled-research-access}).

\section{Existing Developer Analyses}\label{existing-developer-analyses}

Anthropic, OpenAI, Microsoft, and Google have each published analyses of their usage data. Many of them classify work activity against O*NET, which links each of its roughly 1,000 occupations to a set of task statements (about 19,000 in all) and each task to a set of Detailed Work Activities (DWAs; about 2,000). O*NET groups DWAs into 332 Intermediate Work Activities (IWAs), and IWAs into 41 Generalized Work Activities (GWAs; \cite{ONETDatabase2026}). \hyperref[tab:1]{Table~1} summarizes the main differences in data, methods, and outputs across these research programs.

\afterpage{%
{\footnotesize\setstretch{1.03}
\begin{landscape}
\setlength{\columnwidth}{238mm}\setlength{\hsize}{238mm}\setlength{\linewidth}{238mm}\setlength{\textwidth}{238mm}\renewcommand{\arraystretch}{1.02}%
\phantomsection\label{tab:1}%
\begin{longtable}{>{\raggedright\arraybackslash}p{(\columnwidth - 12\tabcolsep) * \real{0.15}}>{\raggedright\arraybackslash}p{(\columnwidth - 12\tabcolsep) * \real{0.17}}>{\raggedright\arraybackslash}p{(\columnwidth - 12\tabcolsep) * \real{0.2}}>{\raggedright\arraybackslash}p{(\columnwidth - 12\tabcolsep) * \real{0.215}}>{\raggedright\arraybackslash}p{(\columnwidth - 12\tabcolsep) * \real{0.175}}>{\raggedright\arraybackslash}p{(\columnwidth - 12\tabcolsep) * \real{0.09}}}
\multicolumn{6}{@{}p{\linewidth}@{}}{\tabletitle{Table 1: Comparison of developer usage data analyses}}\\
\tabtop
\rowcolor{TableHeader}\textbf{Study} & \textbf{Product and accounts} & \textbf{Period and sample} & \textbf{How use is classified} & \textbf{Breakdowns by place and user} & \textbf{Public data} \\
\tabmid
\endfirsthead
\multicolumn{6}{@{}p{\linewidth}@{}}{\tabletitlecont{Table 1 (continued)}}\\
\tabtop
\rowcolor{TableHeader}\textbf{Study} & \textbf{Product and accounts} & \textbf{Period and sample} & \textbf{How use is classified} & \textbf{Breakdowns by place and user} & \textbf{Public data} \\
\tabmid
\endhead
\tabbottom
\endfoot
\tabbottom
\multicolumn{6}{@{}p{\columnwidth}@{}}{\rule{0pt}{10pt}\emph{Notes:} V1--V7 are the seven editions of Anthropic's Economic Index. ``Not stated'' means that the study does not give the information. Anthropic has also released data from its labor market impacts study \parencite{MassenkoffMcCrory2026} and its external research pilot (Section~\ref{the-role-of-frontier-ai-developers}). DWAs, IWAs, and GWAs are Detailed, Intermediate, and Generalized Work Activities, three levels of the O*NET hierarchy. ATUS is the American Time Use Survey; ISCO-08 is the International Standard Classification of Occupations.}\\
\endlastfoot
\multicolumn{6}{l}{\rule[-2.5pt]{0pt}{12.5pt}\color{PaperBlueDark}\textbf{Anthropic}} \\*
\textbf{Economic Index, V1--V7}\newline Seven reports, Feb 2025 -- Dec 2026 & Claude.ai and desktop app: chat, and Cowork from V6. First-party API from V3. Claude Code in parts of V6 and V7 & V1--V6: Dec 2024 -- Jun 2026; 1M conversations per report to V5, then continuous hourly sampling (volume undisclosed). V7: Oct -- Nov 2026, usage linked to survey & O*NET tasks; five interaction modes grouped as augmentation or automation. From V4: work, coursework, or personal use; autonomy score (1--5). In V6: 30+ output types & 150+ countries and all US states from V3. Occupation, gender, and experience of survey respondents (\textasciitilde{}9,700 in V6; \textasciitilde{}17,650 employed in V7) & Datasets on Hugging Face \\
\specialrule{0.3pt}{2pt}{2pt}
\textbf{Monthly data}\newline \textcite{AnthropicMonthly2026}, from Dec 2026 & Chat, Cowork, and Claude Code on Free, Pro, and Max plans; first-party API & Chat: from Apr 2024. Other products: from Apr 2026. Continuous hourly sampling (volume undisclosed) & O*NET tasks, DWAs, IWAs, and GWAs; interaction modes & Countries and US states for chat and Cowork; global only for Claude Code and the API & Datasets on Hugging Face, monthly \\
\specialrule{0.3pt}{2pt}{2pt}
\textbf{Claude Code study}\newline \textcite{HitzigAgenticCoding2026}, June & Claude Code; plans not stated & Oct 2025 -- Apr 2026; \textasciitilde{}400k sessions from \textasciitilde{}235k people & Nine work modes; user and model shares of planning and execution decisions. No work/non-work split & Occupation group inferred from the session. No geography & None \\
\tabsep
\multicolumn{6}{l}{\rule[-2.5pt]{0pt}{12.5pt}\color{PaperBlueDark}\textbf{OpenAI}} \\*
\textbf{NBER study}\newline \textcite{Chatterji2025}, September & Consumer ChatGPT & May 2024 -- Jun 2025; 1.1M conversations & O*NET IWAs; custom topics; user intent (asking, doing, expressing); work or non-work & Age (self-reported), gender (inferred), occupation and education (data clean room). No country breakdown & Classified WildChat sample \\
\specialrule{0.3pt}{2pt}{2pt}
\textbf{Signals}\newline \textcite{OpenAISignalsData}, from Feb 2026 & Consumer ChatGPT & From Jul 2024; 1M messages per month in v3.0 & O*NET IWAs; custom topics; user intent; work, schoolwork, or other & IWAs for nearly 100 countries; topics by country and US state; age (self-reported) and gender (inferred) & Portal, monthly and quarterly \\
\specialrule{0.3pt}{2pt}{2pt}
\textbf{Enterprise Signals}\newline \textcite{OpenAIB2BSignals2026}, from May 2026 & Enterprise use of ChatGPT, the API, Codex, and Agent; also ChatGPT Work and Dots in the Dec 2026 edition & From Apr 2025; aggregated tokens and messages & Broad message types; O*NET work activities from Dec 2026. No work/non-work split & Industry, business function, and occupation. No geography & Portal \\
\specialrule{0.3pt}{2pt}{2pt}
\textbf{Codex study}\newline \textcite{johnston2026codex}, June & Codex: individual, organizational, and OpenAI's internal users & Aug 2025 -- Jun 2026; samples of 0.1 to 4 percent of users, depending on the analysis & Custom two-level task taxonomy; estimated human completion time, concurrency, runtime, and use of skills and tools; user personas & Occupation group and seniority from job titles, for organizational users. No geography & Web visualization only \\
\specialrule{0.3pt}{2pt}{2pt}
\textbf{Organizational-use study}\newline \textcite{ChatterjiOrg2026}, August & ChatGPT Enterprise & Adoptions Jan 2024 -- Mar 2026; 1,764 organizations and 17.4M messages; task analysis covers 973 organizations and 8.7M messages & Custom taxonomy of \textasciitilde{}60 tasks. No work/non-work split & Job class and seniority from administrative titles; industry; financials for US public companies. No geography & None \\
\specialrule{0.3pt}{2pt}{2pt}
\textbf{Cross-occupation reports}\newline \textcite{ChinRichmond2026}, July; \textcite{RichmondChin2026}, September & Individual ChatGPT accounts linked to ChatGPT Business & First: 800k+ messages, period not stated. Second: Apr -- Jul 2026, 1.5M+ messages & O*NET DWAs; six types of prompt content (second report). Work-related messages only & Department or role (self-reported). US only & None \\
\specialrule{0.3pt}{2pt}{2pt}
\textbf{Upwork study}\newline \textcite{ChinEtAl2026Upwork}, November & Individual ChatGPT accounts, compared with Upwork job postings & Jan 2025 -- Jun 2026; 36,896 conversations & Upwork's 64 work subcategories. Work and personal use pooled; schoolwork excluded & None; geography not stated & None \\
\tabsep
\multicolumn{6}{l}{\rule[-2.5pt]{0pt}{12.5pt}\color{PaperBlueDark}\textbf{Microsoft}} \\*
\textbf{Tomlinson study}\newline \textcite{tomlinson2025working_with_ai}, July & Bing Copilot (now Microsoft Copilot), consumer & Jan -- Sep 2024; 200k conversations & O*NET IWAs, separately for user goals and AI actions. No work/non-work split & US only. No user characteristics & GitHub repository \\
\specialrule{0.3pt}{2pt}{2pt}
\textbf{Copilot Report}\newline \textcite{MicrosoftCopilotReport2025}, December & Microsoft Copilot, consumer & Jan -- Sep 2025; 37.5M conversations & Custom topics and intents. Work use inferred only indirectly, from device and time of day & Device type. No geography & None (aggregates in the report) \\
\specialrule{0.3pt}{2pt}{2pt}
\textbf{Counts study}\newline \textcite{Counts2026}, May & M365 Copilot Chat, enterprise; excludes educational institutions and EU Data Boundary traffic & Jun -- Sep 2025: \textasciitilde{}5.5M sessions, mostly for intent trends. Feb 2026: 105k conversations for work activities & O*NET IWAs, separately for user goals and AI actions; custom intents; work or non-work & Occupation group from job titles; industry. No geography & None \\
\tabsep
\multicolumn{6}{l}{\rule[-2.5pt]{0pt}{12.5pt}\color{PaperBlueDark}\textbf{Google}} \\*
\textbf{ATLAS 1.0}\newline \textcite{iscenko2026atlas}, July & Gemini app, AI Mode, and free-tier Gemini API; no paid API or enterprise use & Apr 6--19, 2026; 15M interactions in \textasciitilde{}550k clusters & Work: O*NET tasks. Non-work: ATUS activities. Five intents, from task automation to information retrieval; expertise & 150+ countries; language (143) & Explorer with three CSV files \\
\specialrule{0.3pt}{2pt}{2pt}
\textbf{ATLAS 2.0}\newline \textcite{AbiRafeh2026}, December & As 1.0, with signed-out web users of AI Mode & Aug 29 -- Oct 9, 2026; 60.3M interactions & As 1.0, also at DWA, IWA, and GWA level, with occupations mapped to ISCO-08 & 150+ countries, 50 US states, and 1,445 European regions; device type; age group (signed-in Gemini app users) & None at release \\
\end{longtable}
\end{landscape}
}%
}

\subsection{Anthropic's Economic Index}\label{anthropics-economic-index}

Anthropic has published seven editions of the Economic Index between February 2025 and December 2026 \parencite{anthropic2025claude37insights,AnthropicIndexGeo,AnthropicIndexPrimitives,handa2025economictasksperformedai,LegateYang2026,massenkoff2026learning,MassenkoffCadences2026}.\footnote{The first six reports draw on conversation data from December 2024 and January 2025 (V1), February and March 2025 (V2), August 2025 (V3), November 2025 (V4), February 2026 (V5), and April to June 2026 (V6). The reports were published in February 2025 (V1), March 2025 (V2), September 2025 (V3), January 2026 (V4), March 2026 (V5), and June 2026 (V6). The seventh (V7), published in December 2026, links survey responses to usage from October 7 to November 13, 2026, and was released with monthly data covering April 2024 to October 2026.}

In the first five editions, Anthropic mapped a sample of around one million Claude.ai conversations onto O*NET task statements using the Clio privacy-preserving classification framework \parencite{tamkin2024clio}, since renamed Anthropic Insights \parencite{Anthropic2026Independent}. The framework uses a model to summarize each conversation and then groups similar conversations into clusters, keeping only those above minimum numbers of accounts and conversations. This means that analysts can study patterns of use without reading the conversations themselves. Conversations are assigned to one of five interaction modes grouped under augmentation and automation \parencite{handa2025economictasksperformedai}. From the third edition (September 2025) onward, a separate first-party API sample provides a partial window into enterprise usage,\footnote{First-party API refers to traffic that enterprises and software builders send directly to Anthropic via its API, distinct from traffic routed through cloud intermediaries such as Amazon Bedrock or Google Vertex AI. Amazon states that model providers have no access to the prompts and completions of Bedrock customers \parencite{AWSBedrock}.} and geographic disaggregation extends to more than 150 countries and all US states; from the fourth (January 2026) onward, conversations are also classified as work, coursework, or personal use.

The June 2026 report replaced the periodic seven-day samples with continuous higher-rate sampling that resolves usage to the hourly level, and rebuilt the O*NET classifier on the February 2026 release of the taxonomy. It also added a classifier that labels each conversation's output, or artifact, across more than 30 categories, reported alongside the autonomy score introduced in January 2026, which rates from 1 to 5 how much autonomy Claude had to make decisions \parencite{AnthropicIndexPrimitives}. The report also pools conversations from chat and from Cowork (Anthropic's agentic assistant for knowledge work), and gives monthly figures for these and for first-party API traffic \parencite{MassenkoffCadences2026}. It introduces the Anthropic Economic Index Survey, launched in April 2026 and sent to a random sample of Claude users, which asks about occupation and experience of AI at work. The authors match the responses to a sample of each respondent's sessions under privacy-preserving methods, which gives roughly 9,700 linked responses.

The seventh edition, published in December 2026, is mainly a study of labor market outcomes. It compares productivity, unemployment, and pay across US industries and occupations using a usage-based exposure measure, and links about 17,650 employed survey respondents to their chat, Cowork, and Claude Code use between October 7 and November 13, 2026 \parencite{LegateYang2026}. The survey has run monthly since April 2026, and about 650 employed respondents were interviewed in both April and October. With the report, Anthropic published a monthly series of its usage data. The series begins in April 2024 for chat (which includes Cowork from April 2026) and in April 2026 for Claude Code and the first-party API, and Anthropic said it would add each new month about 45 days after the month ends \parencite{AnthropicMonthly2026}. The data are published for O*NET tasks and for DWAs, IWAs, and GWAs, and each release carries a version number and a changelog.

Anthropic has also published a separate study of agentic coding, which is based on roughly 400,000 Claude Code sessions from October 2025 to April 2026 \parencite{HitzigAgenticCoding2026}. The authors restrict their attention to interactive command-line, web, and desktop use (excluding headless and programmatic sessions), group sessions into nine modes of work, and examine how planning and execution are divided between users and the model. They use signals such as passing tests and commits to assess successful task completion.

\subsection{OpenAI's Studies and Signals Portals}\label{openais-studies-and-signals-portals}

This review covers eight OpenAI releases: two data portals and six papers and reports. The portals, Signals \parencite{OpenAISignalsData} and Enterprise Signals (\cite{OpenAIB2BSignals2026}; launched as B2B Signals in May 2026), publish recurring statistics on consumer and enterprise use. The first of the papers, a National Bureau of Economic Research (NBER) working paper, covers consumer use of ChatGPT \parencite{Chatterji2025}. The other five appeared in 2026: a June study of agentic usage on OpenAI's Codex agent \parencite{johnston2026codex}; a July report on work that crosses occupational boundaries \parencite{ChinRichmond2026} and a September follow-up on how workers do that work and whether it recurs \parencite{RichmondChin2026}; an August working paper on organizational use \parencite{ChatterjiOrg2026}; and a November report with Upwork that compares ChatGPT use with freelance job postings \parencite{ChinEtAl2026Upwork}.\footnote{OpenAI has also published a separate report on enterprise usage \parencite{OpenAIEnterprise}, which reports adoption metrics, survey findings, and broad task categories by department rather than classified conversation data mapped to occupational taxonomies, and an AI Jobs Transition Framework that combines exposure measures with ChatGPT usage by occupation \parencite{Richmond2026Framework}. OpenAI's Signals program also publishes shorter reports on adoption and on particular uses of ChatGPT, such as wage queries and small-business activity \parencite{OpenAISignalsResearch2026}. This review counts them as outputs of the Signals program rather than as separate releases. In December 2026, OpenAI Economic Research also reported how often business users call its most capable reasoning models, by department and industry \parencite{MokskiSarkar2026}.}

The NBER paper analyzes around 1.1 million conversations uniformly sampled from logged-in consumer users between May 2024 and June 2025, mapping messages to O*NET IWAs, then aggregating to GWAs.\footnote{The NBER paper and Signals exclude users who opted out of training data sharing, self-reported users under 18, and deleted accounts; the NBER paper's message sample also excludes logged-out users (its weekly user totals include them) and deactivated or banned accounts \parencite{Chatterji2025,OpenAISignalsData}.} For a subsample of around 130,000 users, accounts could be matched to publicly available employment records. The authors observe aggregated occupation and education categories for these users through a secure data clean room, in which researchers can run approved queries on the matched data but cannot see individual records. Signals extends this work into a recurring portal that draws 1,000,000 consumer messages per month from July 2024 onward, classifies them by user intent (asking, doing, expressing), and reports breakdowns by country and US state for broad topic categories. Until October 2026, IWA-level outputs covered US messages only; the v3.0 release replaced them with shares of work-related messages by IWA for each country and quarter, covering 165 IWAs in nearly 100 countries from the first quarter of 2025 to the third quarter of 2026, with rarer IWAs grouped into an ``Other IWA'' bucket \parencite{OpenAISignalsData}.

Enterprise Signals rests on privacy-preserving aggregates of enterprise usage of ChatGPT, the API, Codex, ChatGPT Agent, and other tools; its August 2026 update splits messages into broad types such as writing, coding, and system and agent operations by business function. Before December 2026 it mapped none of this activity to an occupational taxonomy. The December 2026 edition covers ChatGPT Enterprise customers from September 2025 to November 2026. It reports, by industry and occupation, the share of output tokens generated by three agentic products (Codex, ChatGPT Work, and Dots); tokens are the basic units of information that models read and generate. It also classifies interactions with ChatGPT, ChatGPT Work, and Codex into O*NET work activities, though it gives little detail on how the classifier works \parencite{OpenAIB2BSignals2026}.

\textcite{johnston2026codex} use Codex data in the form of requests from individual and organizational accounts, as well as from OpenAI's own employees (who provide a leading-edge case), to examine agentic use. The requests are classified using a two-level task taxonomy, and the study reports measures of delegated work, including estimated human completion time, agent concurrency, runtime, and the use of reusable instruction bundles (``Skills'').

\textcite{ChinRichmond2026} identify the occupations of US users from the department and role they report when signing up for ChatGPT Business, and measure how often the work-related messages that the same users send from their individual ChatGPT accounts involve tasks associated with other occupations. In a September follow-up, \textcite{RichmondChin2026} examine whether workers return to these tasks, drawing on more than 1.5 million work-related messages from April to July 2026. For the third report in the series, produced in collaboration with Upwork, \textcite{ChinEtAl2026Upwork} classify a sample of conversations from individual ChatGPT accounts between January 2025 and June 2026 using Upwork's 64 work subcategories, then compare their distribution across categories with that of Upwork job postings.

In the August 2026 working paper, \textcite{ChatterjiOrg2026} link ChatGPT Enterprise usage to workers' roles and message-level tasks and, for a subset, to public-company financial data from Compustat. Their worker-level sample covers 1,764 organizations and 17.4 million messages. Like the Codex study, it classifies messages using a custom task taxonomy rather than O*NET. Task results rest on a smaller subset of 973 organizations and 8.7 million messages.

\subsection{Microsoft's Copilot Studies}\label{microsofts-copilot-studies}

Microsoft has published three studies.

\textcite{tomlinson2025working_with_ai} examine 200,000 anonymized Bing Copilot conversations from the United States between January and September 2024. Conversations are mapped onto O*NET IWAs, and the user's goal and the AI's action are treated as separate dimensions of each interaction. For each occupation, the study calculates an ``AI applicability score,'' based on work-activity coverage, completion rate, and scope (the share of each activity that Copilot can assist with or perform).

The Copilot Usage Report 2025 \parencite{MicrosoftCopilotReport2025} draws on a larger sample of 37.5 million deidentified conversations, collected daily between January and September 2025. The study uses custom topic and intent categories rather than O*NET, and reports results separately for mobile and desktop use.

\textcite{Counts2026} examine enterprise use of M365 Copilot Chat, using a sample of approximately 5.5 million sessions, most of them to study patterns in user intent over time. The work-activity analysis draws on 105,000 conversations, with another 52,000 used to compare industries. Following \textcite{tomlinson2025working_with_ai}, they map activities to O*NET IWAs, distinguishing between users' goals and Copilot's actions, while a separate two-level taxonomy classifies user intent. The study excludes educational institutions and traffic covered by the EU Data Boundary.

None of the three studies is part of a regular publication series, and each covers a different product, period, or set of users.

\subsection{Google's AI \& Economy ATLAS}\label{googles-ai-economy-atlas}

Google released the first edition of its AI \& Economy ATLAS in July 2026 \parencite{iscenko2026atlas}. The report analyzes 15 million deidentified interactions sampled between April 6 and 19, 2026, from the Gemini app, Google AI Mode (an AI search experience), and the free tier of the Gemini API. It excludes paid API traffic, including all enterprise usage through Google Cloud, as well as Workspace, Antigravity, and Google's other AI products.

The first step of the approach is to classify each conversation as work or non-work and then to summarize it. The authors then make use of Observation Clustering and Taxonomy Organisation (OCTO), a Google DeepMind clustering tool similar in purpose to Anthropic Insights, to group the summaries into around 550,000 semantically related clusters, and taxonomy classification takes place at the cluster level. Work-related clusters map to O*NET task statements through the Standard Occupational Classification (SOC), the US federal system of occupation codes on which O*NET's occupations are based, while non-work clusters map to the American Time Use Survey (ATUS) activity lexicon. Of the analyses reviewed here, only ATLAS maps non-work usage onto an official time-use taxonomy. In addition to these taxonomies, the authors also define bespoke classifiers that include a five-category measure of user intent, the task-type and expertise measures of \textcite{autor2025expertise}, the language of interaction (143 languages pass the report's privacy thresholds), and multimodality.

ATLAS uses this design to produce five groups of measures. The authors first document occupational coverage and task saturation, measured as the share of an occupation's tasks that at least 25 users attempted. They then look at the intent associated with each work cluster, and at usage intensity by occupation, benchmarked against US employment and compared with occupational earnings and education. They also compare non-work usage with the amount of time Americans spend on the same activities, and estimate cross-country differences in usage after adjusting for Google's market penetration using external web-traffic data.

A second edition followed in December 2026 \parencite{AbiRafeh2026}. ATLAS 2.0 analyzes about 60 million interactions: 46.3 million Gemini app and AI Mode conversations sampled between August 29 and September 25, 2026, and 14 million Gemini API calls sampled between September 12 and October 9. AI Mode now includes web users who are not signed in, while enterprise products, the paid Gemini API, and agentic tools remain outside the sample. The report aggregates its task classification to O*NET work activities (DWAs, IWAs, and GWAs), in part, the authors say, to improve comparability with other developers' releases, and maps occupations to an international occupational classification (ISCO-08; Section~\ref{common-definitions-and-reference-classifiers}) so that usage can be set against national employment in 135 countries. It adds estimates by age group, for signed-in Gemini app users, and for 50 US states and 1,445 European regions, and it separates cross-country adoption into weekly users per capita and conversations per user. Its market-penetration adjustment now combines app usage and download shares with web referral shares.

Google added an interactive explorer in September 2026 \parencite{IscenkoStrand2026}, and the explorer page now offers a download of aggregate data \parencite{GoogleATLASExplorer}. Google describes ATLAS as a long-term research program but has not announced a release schedule.

\subsection{Contributions of the Analyses to Date}\label{contributions-of-the-analyses-to-date}

Developers began publishing these analyses on their own initiative: the first appeared in February 2025, a year before the Delhi commitments, and the work came from their own research and policy teams. Anthropic, OpenAI, and Google have since opened aggregated data for external research, as has Microsoft for one study.

Comparisons between predicted exposure and observed use are already informative. \textcite{handa2025economictasksperformedai} report that usage in healthcare lagged Eloundou et al.'s exposure estimates in early 2025, whereas usage for scientific work exceeded them. World Bank analysis of Anthropic's usage data finds that exposure predicts use well overall, with managers a notable exception, showing high predicted exposure but low observed use \parencite{demombynes2026predictions}. Google finds that AI is also used for tasks associated with many manual trades, mostly as information support for physical work, although nearly a third of heavily physical occupations show no observed use \parencite{iscenko2026atlas}.

Change over time has become visible as a result of repeat analyses, especially those from Anthropic. The share of conversations classified as directive delegation, an automation mode in which users assign the model a complete task, rose from 27 to 39 percent between late 2024 and August 2025, then fell to 32 percent by November 2025. Claude.ai usage as a whole also shifted back toward augmentation, though automation remained above its early-2025 level \parencite{AnthropicIndexGeo,AnthropicIndexPrimitives}. On Claude Code, the share of sessions devoted to debugging nearly halved over seven months, while the estimated value of a typical task increased \parencite{HitzigAgenticCoding2026}. OpenAI's Signals data also show ChatGPT being used for a wider range of activities over time \parencite{OpenAIExpandingWork2026}. Such trends can reflect changes in who the users are as well as in how they use AI, and the two need to be separated. OpenAI, for example, attributes a fall in the work share of ChatGPT messages mainly to changes within cohorts of users who signed up at the same time, not to the arrival of new users \parencite{Chatterji2025}.

The analyses also show cross-sectional patterns, including how AI diffusion varies across geographies \parencite{AnthropicIndexGeo,iscenko2026atlas}, a pattern Microsoft's telemetry also tracks \parencite{MicrosoftAIDiffusion2026}, and how usage concentrates in higher-paid, more educated occupations \parencite{iscenko2026atlas}. Enterprise data reveal differences between firms and workers. Among US public companies, ChatGPT Enterprise adoption concentrates in larger, more R\&D-intensive firms. Among active users in the sample, early-career workers use AI more intensively than their more senior colleagues \parencite{ChatterjiOrg2026}.

Recent analyses have begun to examine the use of AI for tasks outside people's own occupations. In OpenAI's data, more than two-fifths of the occupation-specific messages that ChatGPT Business users send from their individual accounts concern tasks historically associated with another occupation, and some of this work recurs from month to month {\DeclareDelimFormat{postnotedelim}{\addsemicolon\space}\parencite[see Section~\ref{measuring-occupation-from-usage-data}]{ChinRichmond2026,RichmondChin2026}}. Anthropic looks instead at success rates: in Claude Code sessions that produce code, each of the ten largest occupation groups succeeds at a rate within seven percentage points of software occupations, and success is associated with domain expertise rather than coding proficiency \parencite{HitzigAgenticCoding2026}. The occupations in that study are inferred from session context and have not been checked against an independent record.

\section{Limitations of Existing Analyses and Open Measurement Challenges}\label{limitations-of-existing-analyses-and-open-measurement-challenges}

These analyses face eight limitations of two kinds, which differ in their cause. Reporting problems arise from what developers publish and how; measurement problems arise because much of what researchers want to know is not recorded in usage data and has to be inferred or brought in from other sources. Two limitations are mainly problems of reporting: the existing studies are not readily comparable, and substantial areas of AI usage are not covered by published analyses. Both could be addressed to a large extent through wider reporting under a common standard. The other six are mainly problems of measurement. A common standard can only contain these, by establishing consistent units of analysis, requiring transparent documentation of methods, and ensuring unvalidated methods are labeled as experimental. Progress on them requires further research and external data, much of it reached through controlled access, and some may never be fully solved. \hyperref[tab:2]{Table~2} summarizes each limitation and possible ways forward.

{\footnotesize\setstretch{1.03}\setlength{\tabcolsep}{4pt}
\phantomsection\label{tab:2}%
\begin{longtable}{>{\raggedright\arraybackslash}p{(\columnwidth - 10\tabcolsep) * \real{0.195}}>{\raggedright\arraybackslash}p{(\columnwidth - 10\tabcolsep) * \real{0.13}}>{\raggedright\arraybackslash}p{(\columnwidth - 10\tabcolsep) * \real{0.32}}>{\raggedright\arraybackslash}p{(\columnwidth - 10\tabcolsep) * \real{0.28}}>{\raggedright\arraybackslash}p{(\columnwidth - 10\tabcolsep) * \real{0.075}}}
\multicolumn{5}{@{}p{\linewidth}@{}}{\tabletitle{Table 2: Eight limitations of existing usage data analyses and possible ways forward}}\\
\tabtop
\rowcolor{TableHeader}\textbf{Limitation} & \textbf{Kind} & \textbf{The problem} & \textbf{What would help to address it} & \textbf{Section} \\
\tabmid
\endfirsthead
\multicolumn{5}{@{}p{\linewidth}@{}}{\tabletitlecont{Table 2 (continued)}}\\
\tabtop
\rowcolor{TableHeader}\textbf{Limitation} & \textbf{Kind} & \textbf{The problem} & \textbf{What would help to address it} & \textbf{Section} \\
\tabmid
\endhead
\tabbottom
\endfoot
\tabbottom
\endlastfoot
\textbf{Comparability} & Reporting & Developers count and classify interactions in different ways and publish their findings on different schedules, so findings cannot be compared directly. Most published statistics show how activity is distributed across tasks, occupations, or geographic areas, but not how much of it there is, so they cannot be added together across platforms. & Adopt a common reporting standard, with totals submitted to a coordinating body, which would combine those that can be summed. Individual developers could already publish totals or an index alongside their existing statistics. & \ref{comparability-across-platforms} \\
\tabsep
\textbf{Unreported activity} & Reporting & Published statistics omit three kinds of activity that some party observes: much enterprise use, traffic routed through cloud intermediaries, and all use on platforms whose developers have not published analyses. & Extend reporting to more developers, enterprise deployments, and cloud intermediaries. & \ref{unreported-activity} \\
\tabsep
\textbf{Representativeness} & Measurement & People choose whether to use AI and which platforms to use, and may use different platforms for different tasks, so no platform's figures represent the workforce, and even comprehensive reporting would describe AI users only. Developers publish little information about the characteristics of their users, which any correction would need. If a firm runs an open-weight model on its own hardware, outside organizations may not observe the usage. & Specify which population and activity each release covers, and report more on users' characteristics. External benchmarks are needed to assess how representative platform data are of the wider economy and, where possible, to calibrate them to it, and surveys to take into account self-hosted systems and the people and firms that do not use AI. & \ref{representativeness} \\
\tabsep
\textbf{Work vs.~non-work} & Measurement & What counts as work-related use varies across studies. Even with a common definition, it is not always possible to establish the purpose of an interaction from its content alone. Independent validation of existing classifiers remains limited. & Adopt a common definition and reference classifier, incorporate relevant metadata, and assess classification accuracy using users' own reports and a shared public benchmark. & \ref{distinguishing-work-from-non-work-usage} \\
\tabsep
\textbf{Occupation} & Measurement & A transcript shows what a user asked an AI system to do, but usually holds no independent record of their occupation or of the purpose the activity serves in their work; people in many occupations (or outside paid work) make the same request. A classifier that cannot see the occupation may assign requests to generic activities, such as editing documents, rather than to the occupation-specific activities they serve. & Collect occupational information directly from users or draw on job titles where available. Treat occupations inferred from usage data as experimental until validated, and report the share of usage in generic activities. & \ref{measuring-occupation-from-usage-data} \\
\tabsep
\textbf{New tasks} & Measurement & New forms of work can emerge long before official task taxonomies are updated. When classifiers can only choose from existing task categories, they may assign new activities to an ill-fitting category or omit them altogether. & Retain and report activity that does not fit existing categories. Use job titles, job postings, and worker interviews to investigate whether it represents new work. & \ref{identifying-newly-emerging-tasks} \\
\tabsep
\textbf{Augmentation vs.~automation} & Measurement & Knowing that a worker used AI for a task does not show how demand for their labor will change. The transcript cannot establish whether the user would have done the task alone, delegated it to a colleague, or forgone it. AI may also raise the value of the remaining human work. & Developers could keep publishing augmentation and automation labels, but these should be presented as descriptive measures with clear definitions and caveats. Researchers can test whether these measures predict later changes in task allocation, hiring, and wages. & \ref{separating-augmentation-from-automation} \\
\tabsep
\textbf{Agentic use} & Measurement & Conversation and message counts treat one prompt and the many steps an agent then takes as a single unit, and methods for classifying those steps (tool calls, file edits) are at an early stage. Anthropic and OpenAI, the two developers reporting task-level agentic measures among the analyses reviewed, use different units and share no workflow definition. & Begin by reporting the share of conversations in which AI takes an action beyond generating text, and the share in which it calls a tool to make a change outside the conversation. Develop a common definition of a workflow and methods for classifying agents' actions and assessing task completion. & \ref{measuring-agentic-ai-use} \\
\end{longtable}
}

\subsection{Comparability Across Platforms}\label{comparability-across-platforms}

Three methodological differences prevent direct comparison across studies: taxonomy, unit of observation, and reporting frequency. Nor can activity yet be added together to obtain meaningful cross-platform aggregates, because most releases give shares but no totals. Consequently, the developers' analyses remain four largely separate accounts of AI use, and differences in the results between platforms may reflect differences in use, differences in measurement, or both.

\textbf{Taxonomies.} Several studies classify activity against O*NET, at different levels of its hierarchy, and others use custom taxonomies. Anthropic maps sampled Claude.ai conversations to O*NET task statements; the classifier in its June 2026 report selects a DWA before identifying a constituent task \parencite{MassenkoffCadences2026}. Google's ATLAS also reports work-related usage at O*NET task level using the same February 2026 O*NET release as Anthropic, but reaches a task through an occupation group and an occupation title. Its non-work usage is instead mapped to the ATUS lexicon \parencite{iscenko2026atlas}. OpenAI's NBER paper and Signals, along with the Bing Copilot and M365 Copilot Chat studies, classify activity at the broader IWA level \parencite{Chatterji2025,Counts2026,tomlinson2025working_with_ai}. Microsoft's Copilot Usage Report uses no O*NET classification at all, instead making use of a custom taxonomy of roughly 300 topic--intent combinations \parencite{MicrosoftCopilotReport2025}.

There is more scope for harmonization in some cases than in others. O*NET links task statements to DWAs and DWAs to IWAs, so Anthropic's and Google's task-level results can be aggregated to IWAs, and since December 2026 both developers have published results at that level themselves \parencite{AbiRafeh2026,AnthropicMonthly2026}. However, aggregating in this way loses information on task variation within an IWA. Some tasks belong to several DWAs. Unless the task-level data identify the relevant DWA, an allocation rule is needed. Harmonization would involve more work for the Copilot Usage Report and OpenAI's organizational-use and Codex studies. Each would require its own mapping to O*NET, since none of the studies provides a crosswalk. OpenAI's studies show how much classification methods can vary within a single developer. The NBER paper and Signals map consumer messages to IWAs \parencite{Chatterji2025,OpenAISignalsData}. The organizational-use study assigns ChatGPT Enterprise messages to roughly 60 custom categories, and the Codex study uses a separate two-level taxonomy for requests \parencite{ChatterjiOrg2026,johnston2026codex}. Since December 2026, Enterprise Signals has also classified enterprise interactions into O*NET work activities \parencite{OpenAIB2BSignals2026}.

\textbf{Unit of observation.} A second difference is in what counts as an observation and the number of labels each observation can receive. Anthropic classifies whole conversations and assigns each a single task, drawn at random from the highest-confidence candidates identified by its classifier \parencite{MassenkoffCadences2026}. Tomlinson et al.'s Microsoft study also works at whole conversation level, but assigns all relevant IWAs separately to the user's goal and the AI system's actions; \textcite{Counts2026} take the same approach for M365 Copilot Chat.

OpenAI focuses on smaller units. Its Signals releases classify sampled user messages while using earlier turns in the conversation as context \parencite{OpenAISignalsData}. The NBER paper follows an intermediate approach, sampling conversations and then selecting one user message from each for classification, again using preceding messages as context \parencite{Chatterji2025}. ATLAS takes a different approach, classifying clusters of semantically similar conversation summaries, so one classification covers many interactions \parencite{iscenko2026atlas}. Even Anthropic's monthly series uses different sampling units across products. For chat it samples sessions active within a given hour, for Claude Code 24-hour segments of sessions, and for its API individual request--response pairs. In October 2026, Cowork switched from Claude Code's unit to chat's \parencite{AnthropicMonthly2026}.

\textbf{Reporting frequencies.} None of the reference periods covers all four developers. From the first quarter of 2025 through the third quarter of 2026, Anthropic's monthly data overlap with OpenAI's quarterly work-activity shares. OpenAI publishes these shares only by country and for work-related messages alone, whereas Anthropic includes personal use and coursework \parencite{AnthropicMonthly2026,OpenAISignalsData}. While Google published its two editions of ATLAS five months apart, it has yet to announce a publication schedule. The Microsoft research studies reviewed here were one-off releases and provide no recurring task-level series.

Regular publication does not guarantee comparability over time, because developers change their methods between releases. Anthropic recommends treating its December 2026 data as a new baseline, separate from earlier reports, after changes in sampling, classification, filtering, and geolocation. The new series also has a break of its own in April 2026, when Cowork sessions were added and the sampling method changed \parencite{AnthropicMonthly2026}. Google cautions that measures resting on specific task assignments, such as task saturation, cannot be compared precisely between its two editions, because the sample is four times larger and the model endpoint changed \parencite{AbiRafeh2026}.

\textbf{Shares without levels.} In general, systematic and regularly available quantitative data on the absolute size of activity have remained relatively limited: most published usage statistics show how activity is distributed across tasks, occupations, or geographic areas, but not how much of it there is. Some earlier Anthropic datasets included raw conversation counts, but these covered the study sample rather than total Claude activity. Anthropic's June 2026 release reports the main task and geographic breakdowns as percentages and indices, and the documentation for its December 2026 release states that its values ``do not measure total usage or its growth'' \parencite{AnthropicMonthly2026}. Microsoft's studies also report sample sizes but not total activity volumes for the services being analyzed.

OpenAI's NBER study provides the clearest exception, reporting total message volumes for consumer ChatGPT plans together with weekly active-user counts \parencite{Chatterji2025}. The first ATLAS report also provides a partial exception. It applies its estimated share of work-related conversational usage to publicly announced monthly-active-user figures for the Gemini app and AI Mode, and estimates that 135--260 million monthly active users use these products for work \parencite{iscenko2026atlas}, though this is an extrapolation rather than a direct count of work users, since a share of usage is not a share of users. ATLAS 2.0 gives no such figure; it estimates instead the share of adults in each country who use conversational AI in an average week, after adjusting for Google's market share \parencite{AbiRafeh2026}. However, ATLAS's task- and occupation-level usage statistics are reported as shares of, or counts within, the study sample rather than service-wide activity counts.

\textbf{Ways forward.} A common reporting standard could address much of this comparability problem (Section~\ref{from-usage-data-to-research-infrastructure}). It would set common reporting units and boundary rules, shared definitions and reference classifiers, and a fixed release schedule. Classified shares would be comparable only as far as the classifiers perform alike on each platform (Section~\ref{validation}). Each developer would also report its totals to a coordinating body, in confidence where needed, and that body would publish combined totals, or an index. A developer need not wait for the standard to publish its own totals, or an index, beside its shares.

\subsection{Unreported Activity}\label{unreported-activity}

Some AI usage is observed by a party that could report it but is not currently reported. Unreported activity falls into three groups: enterprise deployments, traffic routed through cloud intermediaries, and platforms whose developers have not published usage data analyses.

\textbf{Enterprise usage.} Enterprise deployment is where AI is most likely to be built into workflows, which makes it central for labor economists and policymakers. Published coverage of it is partial. Enterprise contracts often restrict analysis of customer data, even in aggregate, which is one reason early work concentrated on consumer accounts. Three developers have since analyzed the enterprise traffic they observe directly. Anthropic has classified a sample of one million first-party API prompt--response pairs, drawn in its September 2025 report from a pool of customers accounting for roughly half of its first-party API usage \parencite{AnthropicIndexGeo}. \textcite{Counts2026} characterize M365 Copilot Chat, an enterprise product deployed across more than a million companies, and OpenAI's organizational-use and Codex studies do the same for ChatGPT Enterprise (1,764 organizations in the worker-level sample) and for organizational accounts on its coding agent \parencite{ChatterjiOrg2026,johnston2026codex}. These 2026 studies classify usage by tasks and occupations but without open data or geographic breakdowns.

Other enterprise reporting is thinner. OpenAI's Enterprise Signals regularly reports adoption intensity across industries and business functions; it mapped none of this activity to a task or occupational taxonomy until December 2026, and gives little detail on the classification into O*NET work activities that it then added \parencite{OpenAIB2BSignals2026}. Logging and data-residency limits also keep some European traffic out of the developer's own view: the first ATLAS report could not classify API calls from European countries because of conversation logging limitations \parencite{iscenko2026atlas}, and \textcite{Counts2026} exclude traffic under EU Data Boundary isolation.

\textbf{Cloud intermediary traffic.} Much enterprise AI usage takes place through cloud platforms such as Amazon Bedrock, Azure OpenAI Service, and Vertex AI, rather than directly through model developers. This is partly a result of firms already relying on these platforms for procurement, billing, security, and data residency. The model developer and the cloud intermediary therefore each see different things. The intermediary typically has information on the customer's industry, firm size, account structure, and deployment context. Developers, on the other hand, observe aggregate data on the volume of traffic their models generate on a cloud platform, but the conversations, customer information, and metadata required to classify usage are not usually available to them. Amazon, for example, states that model providers have no access to Bedrock logs, prompts, or completions \parencite{AWSBedrock}, which is why Anthropic's Economic Index covers first-party API traffic but not Claude traffic on Amazon Bedrock \parencite{massenkoff2026learning}.

Microsoft and Google both offer their own AI products (Copilot and Gemini) and operate cloud platforms that host third-party models (Azure OpenAI Service and Vertex AI). This means that they are able to go further than developers without major cloud platforms in observing AI use, though neither has so far drawn on these additional data in its published research.

\textbf{Non-reporting developers.} Chinese frontier AI developers, whose user bases are expanding rapidly \parencite{MicrosoftAIDiffusion2026}, fall outside the Delhi commitments. None have yet published usage analytics. The gap is wider than China: SpaceXSI is not a signatory and publishes nothing comparable, while signatories including Mistral AI, Meta, and Amazon have yet to publish usage data, their commitments falling due only at the Geneva summit. Meta and SpaceXSI have, however, said they will share some information on usage with the DOL's SI Workforce Hub \parencite{USDOLHub2026}. Microsoft's AI Diffusion reports show how far Chinese systems have spread (they estimate DeepSeek usage in Africa at two to four times the rate in other regions) but not what people use them for \parencite{MicrosoftAIDiffusion2026}.

\textbf{Ways forward.} Closing these gaps depends on reporting by the organizations that hold the relevant data. Developers could report more of their enterprise activity where contracts permit statistical analysis, and seek to revise the contracts that do not. Developers that have not yet published could issue comparable releases, and cloud intermediaries could report volumes and customer characteristics for the traffic they host. Wider reporting would close much of the gap, especially for volumes, but not all of it: some contracts will still bar analysis, intermediaries often cannot classify the content of the conversations they host, and some developers will choose not to report.

\subsection{Representativeness}\label{representativeness}

Even if every gap detailed in Section~\ref{unreported-activity} were closed, usage statistics would not stand for the economy's use of AI. Some usage is observed by no reporting entity at all. Every platform's users are a self-selected group, as are AI users as a whole. The releases also say little about who the self-selected users are, which any correction for self-selection would require.

\textbf{Usage no one observes.} Open-weight models such as Meta's Llama can be downloaded and run by anyone. If they are accessed through a cloud platform, the intermediary observes the traffic. When firms run models on their own infrastructure, usage is not necessarily visible to outside organizations. Comprehensive reporting on self-hosted use would require individual firms to report their activity. Given the collection burden, surveys are likely to be more practical.

\textbf{Self-selected users.} Each platform captures only activity on its own service, and patterns of use differ across platforms. Tasks associated with computer and mathematical occupations, mostly coding, account for roughly a third of the Claude.ai conversations mapped to O*NET tasks across successive editions of the Economic Index up to March 2026 \parencite{AnthropicIndexGeo,AnthropicIndexPrimitives,massenkoff2026learning}. In Anthropic's monthly data, which rest on a newer classifier, the share fell from a peak of 37 percent in March 2025 to 28 percent in March 2026. It was 24 percent in October 2026, after Cowork sessions had been added; Anthropic notes that more coding work is moving to Claude Code, a separate product \parencite{AnthropicMonthly2026}. The OpenAI NBER paper, by contrast, assigns around 4 percent of consumer ChatGPT messages to its own topic category for computer programming \parencite{Chatterji2025}. However, differences in the units counted and the categories used are unlikely to explain all of this large gap, and OpenAI itself attributes it partly to differences between the two user bases \parencite{Chatterji2025}. Whether the platforms attract different users or the same users bring them different work, a platform's figures describe use of that platform rather than the workforce's use of AI, which matters when they are used to measure occupations' exposure to AI \parencite{YinOgut2026}.

The same caution applies across countries. Differences between countries in Claude usage \parencite{AnthropicIndexGeo,AnthropicIndexPrimitives} could reflect how widely frontier AI is used, how familiar people are with Claude, or how far they prefer it to other services.\footnote{Anthropic's cross-country analysis finds that usage per capita rises with GDP per working-age capita and that the task mix varies sharply across countries, with over half of Claude.ai usage in India relating to coding \parencite{AnthropicIndexGeo}. It is always difficult to disentangle the influence of AI diffusion on these patterns from other factors related to Claude's market position, and the data alone cannot apportion the two.} ATLAS attempts to correct for this, adjusting its cross-country comparisons for Google's local market penetration with outside data on web referrals and, in ATLAS 2.0, on app use and downloads; its first release published the adjusted and unadjusted results side by side \parencite{AbiRafeh2026,iscenko2026atlas}. The adjustment is necessarily imprecise, since these sources do not record conversations, and ATLAS 2.0 applies it to Gemini app user counts only.

\textbf{User demographics.} Most published analyses provide little information about user demographics (\hyperref[tab:1]{Table~1}). OpenAI's NBER paper offers the most detail: it uses self-reported age, infers gender from first names, and analyzes aggregated employment and education categories for a subsample matched in a secure data clean room \parencite{Chatterji2025}. Anthropic relies on what respondents to its Economic Index Survey report about themselves, while acknowledging that they are not a representative sample \parencite{MassenkoffCadences2026}. Google and Microsoft provide less: ATLAS 2.0 estimates adoption by age group for signed-in Gemini app users \parencite{AbiRafeh2026}, and \textcite{Counts2026} group enterprise users by job title.

\textbf{Ways forward.} Wider reporting under a common standard cannot on its own resolve representativeness. External benchmarks are needed to assess how representative platform data are of the wider economy and, where possible, to calibrate them to it (Section~\ref{representativeness-statements-and-calibration}), as ATLAS has begun to do across countries. There is also a need for surveys, with carefully constructed questions that take into account self-hosted systems and the people and firms that do not use AI. Benchmarks and surveys will both matter more if Chinese platforms and open-weight models account for a larger share of the global market. There is also strong policy interest in unequal access to and use of AI across income, education, gender, and age groups. National averages can hide such differences, so it would be useful if usage data were released with user characteristics. \textcite{Bjorkegren2026} suggests that early adopters in poorer countries are likely to be wealthier people, and points to indicators in the data developers already collect that could identify poorer users: the price of the handset, the language of a request set against the first languages spoken in the country, and whether use is rural or urban. Where demographic information is collected, releases should show how respondents differ from the broader population.

\subsection{Distinguishing Work from Non-Work Usage}\label{distinguishing-work-from-non-work-usage}

People use AI for tasks both within and outside their jobs. In interpreting the occupational distribution of AI usage, particularly alongside employment figures, it matters which of these uses are counted as work. The answer varies with the developer's definition, and there is little evidence on how reliably classifiers apply those definitions.

\textbf{Definitions and estimates.} Estimates vary considerably across studies. The OpenAI NBER paper classifies more than 70 percent of ChatGPT consumer messages as non-work by mid-2025 \parencite{Chatterji2025}, while Google's ATLAS has the non-work share of conversational usage at 86.5 percent in its first edition and 90.3 percent in its second, two samples that Google notes are not strictly comparable \parencite{AbiRafeh2026,iscenko2026atlas}. Anthropic's January 2026 report differentiates between work, coursework, and personal use, finding that 46 percent of Claude.ai usage relates to work, 19 percent to coursework, and 35 percent to personal use \parencite{AnthropicIndexPrimitives}. \textcite{Counts2026}, by contrast, estimate that 82--89 percent of M365 Copilot Chat use, all of it on enterprise accounts, is for work. Although usage patterns may differ across platforms, comparisons are complicated by differences in the units counted, the methods of classification, and the activity covered.

Even where their categories look similar, developers do not define work in the same way. Anthropic defines work-related usage as the tasks undertaken as part of the user's job and it treats coursework separately \parencite{AnthropicIndexPrimitives}. Google similarly restricts work-related use to activities carried out in the course of employment, excluding job seeking, interview preparation, and study \parencite{iscenko2026atlas}. OpenAI uses two work classifiers. The three-way classifier in Signals treats job seeking and self-directed learning as ``Other'' \parencite{OpenAISignalsData}. The binary classifier behind its headline estimates, which uses the same prompt in Signals and the NBER paper, simply asks whether a message is ``related to doing some work/employment'' or not, without any exclusions \parencite{Chatterji2025}. \textcite{Counts2026} at Microsoft use an even broader definition, under which any ``business, work, or professional matters'' count as work, whether or not they relate to the user's own employment.

Estimates also depend on which products are included. ATLAS's occupational statistics cannot be compared directly with estimates for a single product, since they pool the Gemini app and AI Mode with free-tier Gemini API traffic, about 99 percent of which is work-related according to the report \parencite{iscenko2026atlas}.

\textbf{Non-work usage.} Use outside work matters for labor market research in its own right. Most studies report it only as a share or by topic, but ATLAS instead maps it to the ATUS lexicon, finding substantial use for education; interactions with government, legal, and financial services; and household production \parencite{iscenko2026atlas}. Using AI for legal advice or tax filing could reduce demand for paid services, while time saved on household tasks could increase labor supply. It would be useful for a common reporting standard to cover non-work activity as well.

\textbf{Classifier performance.} The reliability of the work/non-work distinction remains an open question. Anthropic, OpenAI, and Google have each published some evidence on the performance of their work classifiers, though they use different validation methods. Anthropic compares its classifier with a researcher's ratings on a small set of transcripts and reports no agreement statistic, while acknowledging that the resulting measure should be interpreted as directional rather than exact \parencite{AnthropicIndexPrimitives}. OpenAI evaluates its classifiers on a human-labeled sample of WildChat \parencite{Zhao2024WildChat} and reports that its work classifier agrees more closely with the most common human label than pairs of human judges agree with each other on average (Cohen's $\kappa$ of 0.83 against 0.66; \cite{Chatterji2025}). The comparison favors the classifier, since a majority label is less noisy than any one judge's. Google also tests its classifier against WildChat ratings and reports about 94 percent accuracy on a separate synthetic test set \parencite{iscenko2026atlas}.

Since human annotators generally have the same information as the classifier, both can make the same mistake, so agreement between them is not necessarily strong evidence that a classification is correct. In some cases, it is impossible to establish the purpose of an interaction from its content alone, and potentially useful information is often unavailable to both since privacy safeguards and classification procedures restrict them to a single message or conversation.

Independent validation has so far been limited. Microsoft's \textcite{Counts2026} publish their classifier prompt but no validation test. OpenAI publishes its prompts and a sample of 100,000 WildChat messages with its classifier's labels, allowing external researchers to re-run the classification on public data, even if they cannot test the classifier against ChatGPT's own conversations \parencite{Chatterji2025}.

Knowing when an interaction took place, on which day of the week, and on what type of device and account could improve classification, though no single indicator establishes work status. An enterprise account does not guarantee work use: Microsoft's classifier labels about 10 percent of enterprise M365 Copilot Chat use as personal, and a further share as unclear \parencite{Counts2026}. Nor is weekend use always personal: Anthropic's classifier labels just under half of weekend chat and Cowork conversations as personal \parencite{MassenkoffCadences2026}.

\textbf{Ways forward.} A common definition of work-related use and a shared reference classifier would make estimates more comparable (Section~\ref{common-definitions-and-reference-classifiers}), but not necessarily more accurate. More reliable classification could combine content-based classification with relevant metadata and validate the result against independent evidence, such as users' answers to optional in-product questions and shared public datasets of conversations with known purpose (Section~\ref{validation}). Releases should also report separately by service line (a specific product, such as a chatbot or a coding agent) and by deployment mode (consumer or enterprise).

\subsection{Measuring Occupation from Usage Data}\label{measuring-occupation-from-usage-data}

A request can reveal what a user has asked an AI system to do without revealing their occupation or the purpose the activity serves in their work. The same request may come from people in different occupations, or from someone using AI for a purpose unrelated to paid work (see \hyperref[box:2]{Box~2}). There are three ways in which analyses attach occupations to usage: they map tasks to the occupations that list them, infer an occupation from the content of conversations, or take it from a record kept outside the conversation.

\begin{paperbox}{Box 2: One Request, Three Possible Users}
\phantomsection\label{box:2}%

\textbf{User request:} Write a Python script that merges all the CSV files in a folder into one file and removes any duplicate rows.

A classifier reading this request might assign the O*NET activity ``Write computer programming code.'' The same request could serve quite different purposes.

\smallskip
{\small
\noindent\begin{tabularx}{\linewidth}{>{\raggedright\arraybackslash}p{0.32\linewidth}>{\raggedright\arraybackslash}X}
\tabtop
\rowcolor{TableHeader}\textbf{Who the user might be} & \textbf{What the user is trying to accomplish} \\
\tabmid
A computer programmer & Maintain a company's data pipeline \\
\tabsep
A financial analyst & Prepare financial data for a monthly analysis of investment performance \\
\tabsep
A student & Clean survey data for a course project (not paid work) \\
\tabbottom
\end{tabularx}
}
\smallskip

\emph{An illustrative request. The request alone reveals neither the user's occupation nor the broader purpose of the activity \parencite{BickSchumacher2026}. Knowing the user was a financial analyst, a classifier could assign ``Analyze business or financial data,'' which O*NET lists for that occupation. Without that knowledge it may assign the coding activity, which O*NET lists for Computer Programmers but not for Financial and Investment Analysts, so the analyst's request would be counted as use by another occupation.}
\end{paperbox}

\textbf{Mapping tasks to occupations.} The first approach relies on an occupational task inventory, which in every analysis to date has been O*NET, and supports two kinds of statistic: coverage measures and occupation shares.

Coverage measures report the share of an occupation's tasks that appears in observed usage, which rises with the size of the sample. Anthropic reports such measures for Claude \parencite{AnthropicIndexPrimitives,handa2025economictasksperformedai}, and \citeauthor{tomlinson2025working_with_ai}'s (\citeyear{tomlinson2025working_with_ai}) AI applicability score has a similar basis: an activity counts toward every occupation in which it appears, weighted by O*NET's importance ratings, so the score measures how applicable AI is to each occupation and not each occupation's share of platform activity.

Occupation shares are harder to estimate. A single O*NET task is often associated with several occupations, so its usage has to be allocated among them, and Anthropic has changed its rule three times.\footnote{Anthropic's first report divided each task's conversations equally among the occupations associated with it \parencite{handa2025economictasksperformedai}. Code in its data repository for the September 2025 report assigned a shared task's full share to every SOC major group in which it appeared and rescaled the group shares to sum to 100 percent \parencite{AnthropicHF,AnthropicIndexGeo}. The June 2026 report, when comparing occupations by their use of tokens, assigns each task to the occupation in which it is usually done \parencite{MassenkoffCadences2026}, and the monthly data released since December 2026 again split a shared task's conversations equally \parencite{AnthropicMonthly2026}.}

\textbf{Inferring occupation from content.} The second approach infers a single occupation from the content of conversations. In ATLAS, where similar conversations are grouped and an occupation and task assigned to each group, 72 percent of clusters were correctly classified at the SOC major group level but only 42 percent at the detailed occupational level in a test using prompts generated by Gemini for known occupations \parencite{iscenko2026atlas}. As with task-based mapping, little can be inferred about work outside users' occupations, since the occupation itself is inferred from the content of the conversations.

In the case of Claude Code, \textcite{HitzigAgenticCoding2026} infer occupation from information such as file names and users' vocabulary, since coding does not necessarily imply employment in a coding occupation. They assign about 70 percent of sessions to one of the 23 SOC major groups, but do not validate these assignments against independently collected occupational data.

\textbf{Occupation from an outside record.} The third approach relies on records kept outside the conversation, among them responses to Anthropic's Economic Index Survey, which the company links to usage \parencite{LegateYang2026,MassenkoffCadences2026}, and the department and role US users report at ChatGPT Business sign-up, used by \textcite{ChinRichmond2026}. \textcite{Chatterji2025} match accounts to employment records in a data clean room. Job titles on managed enterprise accounts lend themselves to classification, as in \textcite{Counts2026} and OpenAI's studies of organizational use and Codex \parencite{ChatterjiOrg2026,johnston2026codex}. Each of these sources covers a potentially unrepresentative subset of both users and workers.

\textbf{The task label.} In all three cases, classifiers generally assign the task without a record of the user's occupation. This matters since O*NET activities describe both what workers do and the purpose it serves in their occupation, and where the latter is unclear much of the usage may be attributed to a few generic activities \parencite{BickSchumacher2026}. In the OpenAI, Anthropic, and Microsoft data the authors examine, the ten largest IWAs account for 46--61 percent of use, compared with 22 percent in their worker survey. Editing written materials, for example, accounts for 15 percent of OpenAI use, yet only 2.4 percent of workers are in occupations that list this activity. Allocating usage only to occupations that list an activity can therefore misattribute it, however it is divided among them. Some difference from the survey would remain even with perfect classification, because the survey counts each worker once per activity and covers only each occupation's ten most important activities, while usage shares depend partly on how many exchanges an activity generates.

\textbf{Work outside the user's occupation.} An outside record also makes it possible to measure how often people use AI for work outside the traditional scope of their occupation, which has important implications for hiring and training. \textcite{ChinRichmond2026} compare users' reported roles with the activities assigned to work-related messages from the same users' individual accounts. They classify 61.5 percent of these messages as generic. Tasks associated with another occupation account for 16.8 percent of all work-related messages, or 43.5 percent once generic messages are excluded.

Anthropic's December 2026 report makes a similar comparison using survey responses. In most occupation groups, respondents' work conversations more often concerned tasks associated with computing occupations, such as software developers and data scientists, than tasks of their own occupation; the exceptions were computing, legal, and education occupations. Among sales workers, 34 percent of work conversations concerned computing tasks and 6 percent concerned sales \parencite{LegateYang2026}.

These are shares of messages or conversations that a classifier associates with another occupation, not shares of work. A task counted as another occupation's may be part of the user's ordinary work (\hyperref[box:2]{Box~2}), as Anthropic notes of its own results. Neither study has a baseline for how often people did such tasks before AI, and both samples are narrow: one covers ChatGPT Business users with self-reported roles, and the other Claude users on personal plans.

\textbf{Ways forward.} Job titles can supply occupational information for managed accounts, but consumer accounts pose a harder problem.

One option is to ask users directly, as labor force surveys do and as Anthropic's Economic Index Survey does \parencite{MassenkoffCadences2026}, though answers may be inaccurate and the users who choose to respond may not be representative of the rest. The second option is to characterize users based on patterns across their sessions rather than single exchanges, which existing studies show can be done while preserving privacy \parencite{Chatterji2025,johnston2026codex,MassenkoffCadences2026}. The third option is to match accounts to job titles or employment records inside a clean room, as \textcite{Chatterji2025} did, but with users' consent and only to build training and test sets, not to label users in production.

The task label needs attention as well. \textcite{BickSchumacher2026} ask workers which of their occupation's activities they perform with AI. Where the user's occupation is known, a classifier could similarly begin by checking whether the conversation fits any of those activities. Since this could lead it to overlook work outside the occupation, developers should report the results of classifying the same conversations both with and without that information. Usage in generic activities could also be reported as a category of its own, as \textcite{ChinRichmond2026} do, and not allocated to the few occupations that list them. Whichever method developers use to allocate tasks to occupations, they should document changes to it, recalculate earlier figures where possible, and flag breaks in the series where they cannot.

\subsection{Identifying Newly Emerging Tasks}\label{identifying-newly-emerging-tasks}

Frontier AI may not only allow people to cross occupational boundaries; it is also expected to enable new forms of work. Creation of new work has been important historically: past technologies led to new tasks and occupations, which until recent decades offset the work that they automated \parencite{AcemogluRestrepo2019}. \textcite{Autor2024} estimate that around 60 percent of US employment in 2018 was in job titles that had not existed in 1940; census respondents' write-in job titles recorded this work before the published occupation categories changed.

AI-enabled work can be new in several ways: an existing task performed in a new way, a new task within an existing occupation, a new combination of tasks, and eventually a new occupation. Usage data are particularly well placed to detect the first kind of change, since they capture requests as they are made, from which the task can be inferred, and can detect the second and third where the user's occupation is known or a user can be followed across sessions. On their own, however, they are less able to establish whether changes lead to new jobs or occupations, which requires additional evidence from job titles or job postings. Nor does a new task in usage data necessarily mean new work for people, since AI may carry out most of it itself. None of the analyses reviewed here tests systematically for new tasks.

One problem is that occupational taxonomy revision is very slow. When the O*NET team identifies a new task, drawing on feedback from surveyed workers, research into emerging technologies, and professional associations, they publish it in a separate Emerging Tasks file as a candidate for later rounds of data collection \parencite{ONETDatabase2026}. O*NET returns to each occupation at long intervals \parencite{meisenbacher2025onet}, so a new task stays off the list until O*NET surveys that occupation again. At the occupation level, the Office of Management and Budget revises the SOC roughly once a decade, most recently in 2018 \parencite{BLS_SOC}.

A second problem is that developers mostly ignore activity that falls outside of tasks in established taxonomies. Anthropic and Google classify conversations against O*NET's existing task statements, and neither pipeline can return a task outside that list. ATLAS uses constrained decoding, so that its classifier can return only one of the categories it is given \parencite{iscenko2026atlas}. Anthropic's classifier picks from up to 300 candidate task statements, must return one of those statements word for word, and has no option for work that matches none of them \parencite{MassenkoffCadences2026}. Anthropic's first report excluded conversations judged not to involve an occupational task \parencite{handa2025economictasksperformedai}, while OpenAI's NBER study applies an ``Ambiguous'' label to 4.5 percent of messages, a label its validation sample shows to consist mostly of greetings and empty prompts rather than unclassifiable work \parencite{Chatterji2025}. Activity that sits awkwardly within existing taxonomies is therefore either absorbed into an established category or set aside altogether.

\textbf{Ways forward.} Developers should retain and report activities for which there is no suitable category in the existing taxonomy, rather than discarding them or assigning them to the closest one. Both Anthropic and Google already cluster conversations from the bottom up (Google as a step before classification, Anthropic alongside it), and clusters that map poorly onto established taxonomies would be a natural place to begin looking for new tasks. Google itself lists the detection of new, AI-enabled work categories as an open question \parencite{iscenko2026atlas}.

Not all unmatched activity will reflect new work, and candidate tasks would need to be checked against other sources of evidence, in particular job titles, job postings, and worker interviews. One example of worker interviews is TaskNet (developed by researchers at Stanford, Mercor, the National Center for O*NET Development, and NBER), which uses a language model to interview workers about their tasks \parencite{WangTaskNet2026}. Across its first six occupations, TaskNet identified 79 tasks that O*NET analysts validated but that had no counterpart in the existing taxonomy. As the authors note, 20 percent of the 79 tasks depend on a recent tool or practice. Over half, however, concern the kinds of work needed to keep an occupation running that rarely warrant a mention in a formal job description, illustrating why an omission need not imply novelty. Similar checks on tasks found in usage data could help distinguish the two cases, allowing researchers to study new work before official descriptions catch up and potentially informing revisions to O*NET or whichever taxonomy the standard adopts. Developers could carry out this work internally, and could run external researchers' code on their own systems (in-house execution; Section~\ref{controlled-research-access}).

\subsection{Separating Augmentation from Automation}\label{separating-augmentation-from-automation}

A fundamental question for labor market policy is which jobs stand to gain or lose as AI diffuses. AI's ability to perform a task is often equated with automation risk, even though it reveals little about whether the worker doing that task will be displaced \parencite{Eloundou2024}. A role is automated to the extent that AI does work its holder would otherwise have done, and augmented to the extent that AI helps its holder do more or better work. Usage data alone cannot distinguish automation from augmentation of a role, since this requires some knowledge of what the user would have done in the absence of AI. A transcript of the task offers no way to tell whether they would have undertaken it alone, delegated it to a colleague, paid an outside provider, or gone without. Automation and augmentation can also occur together, even within one occupation -- for example, companies that adopt AI tend to shift from junior toward senior workers within occupations, which is consistent with AI automating junior work while augmenting senior work \parencite{ChandarKleinTeeselink2026}; the consequences for workers depend in part on which tasks are automated \parencite{autor2025expertise}, how the value of the remaining tasks changes \parencite{GansGoldfarb2026}, and how firms and consumers respond to the resulting productivity gains.

Anthropic and Google describe their interaction taxonomies in the language of augmentation and automation, but their labels describe how users and the model interact, not the effects on labor demand. Anthropic groups its five interaction modes under augmentation, in which the user remains in the loop (learning, task iteration, validation), and automation, in which the model executes a delegated task (directive delegation, feedback loops); a Claude-based classifier assigns each conversation a mode from the transcript \parencite{AnthropicIndexPrimitives,handa2025economictasksperformedai}. The authors of the first report note that they may underestimate augmentation, since a transcript cannot show how Claude's outputs are used and users may edit responses outside the chat window \parencite{handa2025economictasksperformedai}. ATLAS assigns each work cluster one of five intents, from task automation, where the model executes the task end to end, through partial drafting, review, and ideation, to information retrieval \parencite{iscenko2026atlas}; because ATLAS labels clusters, one label can cover conversations with different intents.

The other two developers characterize interaction patterns without classifying them as automation or augmentation. OpenAI classifies consumer messages by user intent: asking (seeking information), doing (asking the model to produce something), or expressing (conversational or affective use) \parencite{Chatterji2025}. \citeauthor{tomlinson2025working_with_ai}'s (\citeyear{tomlinson2025working_with_ai}) Microsoft study separates user goals from AI actions; the authors relate this distinction to the automation question but warn against reading it as a measure of automation or augmentation.

Although Anthropic's augmentation and automation labels describe interactions rather than effects on labor demand, researchers have used them as proxies in studies of labor market outcomes. In constructing a national measure of observed exposure for each occupation, Anthropic's \textcite{MassenkoffMcCrory2026} combine theoretical language model capabilities with Claude usage, giving automated uses full weight and augmentative uses half. Although projected employment growth is slightly lower in more exposed occupations, the Current Population Survey shows no systematic increase in unemployment among workers in the most exposed occupations and only tentative evidence of slower hiring of young workers. Using this measure, Anthropic's December 2026 report finds no visible effect on unemployment or pay, but faster productivity growth in more exposed industries and declining college enrollment in more exposed majors, neither of which it attributes to AI alone \parencite{LegateYang2026}. \textcite{BrynjolfssonChandarChen2026}, using Anthropic's labels, find that the relative decline in employment of young workers is concentrated in occupations where a larger share of Claude use is labeled as automation.

\textbf{Ways forward.} Comparisons across places as well as occupations would offer a sharper test of whether labor market outcomes change more where AI use is higher, either overall or for uses classified as automation. National shocks that affect exposed occupations, such as a rise in interest rates (Section~\ref{where-usage-data-fits-in-the-evidence-base}), could then be separated more easily from the effects of AI, though local AI use may itself respond to local labor market conditions. Developers could continue to publish augmentation and automation labels or delegation scores as descriptive measures, with clear definitions and caveats, while researchers assess how well they predict subsequent changes in task allocation, hiring, wages, or occupational structure wherever these are observed. Some comparisons are already possible. Anthropic publishes a monthly index of usage per capita for every US state from April 2024 \parencite{AnthropicMonthly2026}, which could be examined alongside state-level job postings and wage statistics, although it covers only one platform's personal plans and shows each state's usage relative to other states, not its growth. The same release is a weaker basis for comparing what AI is used for in each state, as it names few tasks in the smallest ones and the mix of occupational tasks appears to vary little between states. It gives automation and augmentation shares for each state but breaks them down by task only for the global sample, which makes it difficult to separate differences in automation from differences in the mix of tasks. More detailed comparisons, such as of usage by occupation within a local labor market, and tests on firm-level usage linked to confidential records would require controlled access.

\subsection{Measuring Agentic AI Use}\label{measuring-agentic-ai-use}

Conversation and message counts do not capture agentic activity well. The developers that report such activity use different units, and they share no common definition of a workflow, broadly the whole of an agent's work toward one goal.

The first studies of chatbot use took messages or conversations as their units of analysis: a user submits a prompt, and the model responds. These units are less useful in the case of agents, since a single prompt may lead an agent to call tools, edit files, run code, and check its work without further instructions.

Delegating more of a task may mean that it takes fewer messages to complete. For a blog post or article, Anthropic's June 2026 report gives a median of 13 rounds of interaction in chat or Cowork and just one human prompt in Claude Code \parencite{MassenkoffCadences2026}. Counting each conversation once would roughly reflect the number of articles or posts produced in this example, though not their length or quality. Had messages been counted instead, there would appear to be several times as much activity in chat or Cowork. Conversation counts overlook the difference in delegation, which the report measures separately by rating the model's autonomy. Across the 31 categories of output studied, Claude Code received higher autonomy scores than chat and Cowork taken together in 26.

In Anthropic's study of Claude Code, a user prompt sets off about ten model actions on average and sometimes more than a hundred \parencite{HitzigAgenticCoding2026}, while a Codex task may run independently for minutes or hours. Since standalone counts of conversations, sessions, or users give equal weight to units of very different size, they are increasingly incomplete. By June 2026, Codex represented 63.3 percent of the output tokens that OpenAI's organizational users generated across Codex and ChatGPT, although only 17.3 percent of these users had used Codex in the previous 28 days \parencite{johnston2026codex}: how large agentic use appears therefore depends on the measure. Agentic activity is not confined to agentic products either, since chatbots now call tools within ordinary conversations \parencite{johnston2026codex}.

Both Anthropic and OpenAI measure agentic activity directly, though in different units and with different approaches. \textcite{HitzigAgenticCoding2026} measure agentic use on Claude Code by session, classifying each session into one of nine modes of work (such as building, fixing, or operating software) and recording what share of planning and execution decisions the user, rather than the model, made. OpenAI's Codex study instead takes the delegated workflow as its unit, measuring it through classified requests and turns, and reporting estimated human completion time, agent concurrency, and runtime \parencite{johnston2026codex}. The two sets of measures are not directly comparable, and the developers do not use common definitions of delegation, autonomy, or successful completion. Among the analyses reviewed here, Claude Code and Codex are the only agentic products for which task-level measures are separately reported.

In one respect, agentic activity may be easier to measure than chatbot use: the records of agents often contain evidence of whether a task was completed. Agents typically operate inside the task's own environment, and so leave observable traces of their progress (an edited file, say, or a submitted pull request). In their study of Claude Code sessions, \textcite{HitzigAgenticCoding2026} draw on this kind of evidence: they count a session as a verified success only where a classifier judges it successful and the transcript shows at least one hard signal, such as commits matching the work, passing tests, or explicit confirmation from the user. Sessions attributed to computer and mathematical occupations met this standard about 30 percent of the time, and those attributed to other occupations about 26 percent, though other sessions may have succeeded without leaving such evidence. For chatbots, completion has to be inferred from the conversation alone: Microsoft's \textcite{Counts2026} apply a classifier to M365 Copilot Chat transcripts to rate whether each work activity was completed.

\textbf{Ways forward.} A public reporting standard needs a unit for agentic usage, and the workflow is the natural candidate. A workflow would begin when a user sets an agent a goal, whether directly or via a scheduled or automated trigger, and end when the task is completed or abandoned, or after a specified period of inactivity. It would include the model's actions, the results its tools return, any changes made to files or other artifacts, and any human interventions along the way. Workflows would be counted within a service line, the unit in which the standard would report: a goal that a user pursues across two products would appear as a workflow in each.

A common workflow definition would allow measures of agentic use to be compared across coding, browser, spreadsheet, and other agents. A session, by contrast, begins and ends according to the conventions of the product's interface rather than the user's goal. A Claude Code user may pursue several tasks in one session or return to the same goal over several sessions. Sessions have one advantage: a developer can count them from its logs, whereas deciding where a workflow begins and ends requires inference about the user's goal, and it is not yet known how reliably that can be done. Agreeing on a common definition will therefore take time, and in the interim developers should at least document how they draw session and workflow boundaries, since that choice directly determines how many workflows a release records.

Even before developers agree on a workflow definition, their logs can yield two indicators: the share of conversations in which the model took at least one action beyond generating text, and the share in which it called a tool to make a change outside the conversation (Section~\ref{reporting-unit-and-activity-measures}). Even with an agreed unit for counting workflows, establishing what an agent accomplished would require going back to the records of its actions. Neither a workflow count nor the two shares distinguish the work delegated to the agent from the user's contribution or establish whether it succeeded. The Claude Code and Codex studies make a start on these questions using tool calls, file edits, and similar records, with different methods and little independent validation. The resulting measures should remain experimental until these methods have been sufficiently validated.

\section{From Usage Data to Research Infrastructure}\label{from-usage-data-to-research-infrastructure}

\begin{figure}[!htb]
\centering
\resizebox{\linewidth}{!}{%
\begin{tikzpicture}[
  box/.style={draw=black!25, line width=0.5pt, rounded corners=3pt, text width=13.4cm,
              inner xsep=9pt, inner ysep=8pt, align=left, anchor=north west},
  side/.style={text width=3.0cm, align=left, anchor=west}]
\node[anchor=south] (h1) at (7.0,0.35) {\figtwohead{TIER 1: PUBLIC REPORTING CORE}};
\node[box, fill=FigTa] (a) at (0,0)
  {\figtwotier{National aggregates}{Baseline in every release}
   {Totals or an index of activity $\cdot$ active users $\cdot$ breakdowns by task, work-related use, language, and mode of use}};
\node[box, fill=FigTb, below=0.4cm of a.south west, anchor=north west] (b)
  {\figtwotier{Regional aggregates}{Where feasible and safe}
   {Regional matching to labor market statistics $\cdot$ approximate location signal}};
\node[box, fill=FigTc, below=0.4cm of b.south west, anchor=north west] (c)
  {\figtwotier{Enterprise extensions}{Conditional public extension}
   {Breakdowns by industry or firm size, only where the developer observes them, cells pass disclosure rules, and contracts permit}};
\draw[dashed, black!25, line width=0.4pt] ($(c.south west)+(-0.6,-0.6)$) -- ($(c.south east)+(0.6,-0.6)$);
\node[anchor=north] (g) at ($(c.south)+(0,-0.75)$) {{\color{black!70}\itshape\footnotesize Additional governance and disclosure review required}};
\node[anchor=north] (h2) at ($(g.south)+(0,-0.1)$) {\figtwohead{TIER 2: CONTROLLED RESEARCH ACCESS}};
\node[box, fill=FigTd] (d) at ($(c.south west)+(0,-2.2)$)
  {\figtwotier{Controlled aggregate access}{Host institution, national or international}
   {Tables more detailed than the public reporting core, such as region $\times$ industry $\cdot$ disclosure-reviewed outputs $\cdot$ no individual- or firm-level records}};
\node[box, fill=FigTe, below=0.4cm of d.south west, anchor=north west] (e)
  {\figtwotier{Firm-level linkage}{Statistical agency as trusted third party}
   {Firm-level usage records joined to confidential wage, hiring, or administrative records $\cdot$ secure research environment}};
\node[box, fill=FigTf, below=0.4cm of e.south west, anchor=north west] (f)
  {\figtwotier{In-house execution}{Inside the developer's systems, on common terms}
   {Accredited researchers' code runs on conversation and workflow records $\cdot$ only disclosure-controlled outputs leave}};
\node[side] at ($(b.east)+(0.4,0)$) {\figtwonote{Policymakers,\\ researchers,\\ public}};
\node[side] at ($(e.east)+(0.4,0)$) {\figtwonote{Accredited\\ researchers\\ under governance}};
\end{tikzpicture}}
\caption{Two-tier architecture for AI usage data.}
\label{fig:access-architecture}
\end{figure}
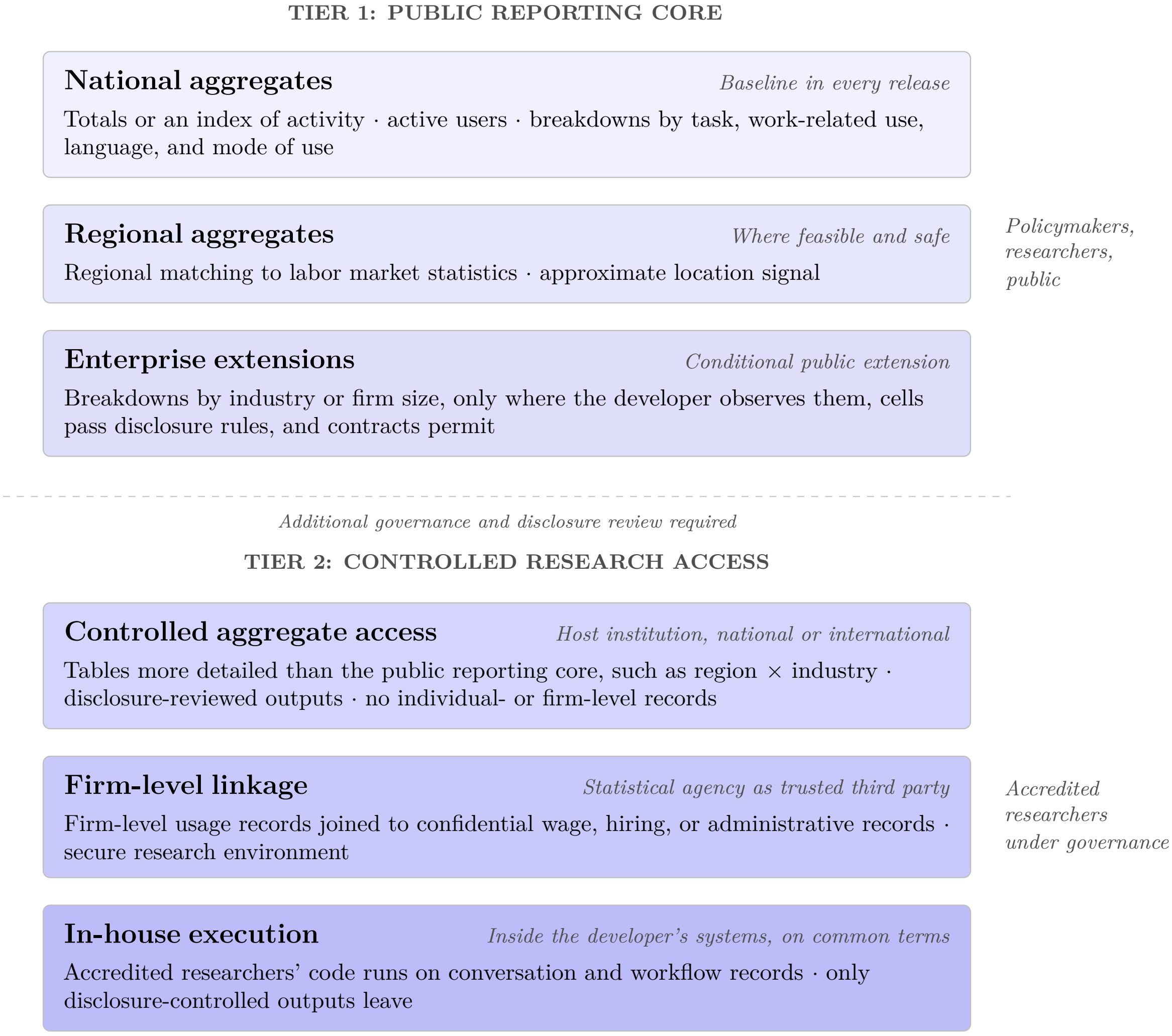

Wider reporting under a common standard could largely address the reporting problems described in Section~\ref{limitations-of-existing-analyses-and-open-measurement-challenges} but would only partly help with the measurement problems, which also require further research on measurement and on linking usage data with complementary external sources. The architecture proposed here therefore has two tiers (Figure~\ref{fig:access-architecture}): a public reporting core, published under a common standard, and controlled research access, which would support methods development and data linking. Neither tier would substitute for the developers' own analyses, which they should remain free to publish (Section~\ref{the-role-of-frontier-ai-developers}).

\subsection{An Architecture for Reporting AI Usage}\label{an-architecture-for-reporting-ai-usage}

The first tier of the architecture is a public reporting core, under which each participating developer would publish privacy-protected aggregate statistics for its own platform at least once a quarter. If these statistics are to reflect actual differences in usage, developers would need to follow common definitions and classification methods (Section~\ref{common-definitions-and-reference-classifiers}), which would be revisited periodically to keep pace with the technology and avoid locking in outdated choices. For each developer, the public reporting core would report how many active users each service line has and how much it is used within a given country or subnational region (as totals or, where these are commercially sensitive, as an index), what proportion of this use is work-related, which tasks appear, the language and mode of use, and how these patterns change over time. User counts and volumes show how widely and intensively each service is used, while the other dimensions show what people use it for. So that it can be matched with other sources, the core should also follow established classifications for work activities and geographical areas. Employment and wage statistics are published by occupation, so activities would have to be linked to them through O*NET, with the limitations described in Section~\ref{measuring-occupation-from-usage-data}.

The second tier is controlled research access, under which accredited researchers could work with data that are too sensitive for open release. It could take three forms (Section~\ref{controlled-research-access}). Under controlled aggregate access, researchers would query tables more detailed than those in the public reporting core. Under firm-level linkage, a statistical agency would join developers' records of their enterprise customers to confidential employer records, and under in-house execution, researchers' code would run inside the developer's own systems. Access to official statistics is already divided into two such tiers: labor force surveys, for example, publish core aggregates openly while allowing accredited researchers access to confidential microdata under disclosure control. Developer releases have (to date) been public, though some developers now run their own access programs (Section~\ref{the-role-of-frontier-ai-developers}).

Even on its own, the public reporting core would be useful, since harmonization would reduce differences between platforms that are due solely to the methods used. The standard includes validation and experimental labels because the same classifier may still perform differently on each platform (Section~\ref{validation}). Of the questions in Section~\ref{introduction}, however, only some could be answered from the core. It would show which activities people use AI for and how the mix changes over time. The share of use that fits no category could give a first sign of new tasks, although most are likely to fit an existing IWA and would appear only at the optional second step of classification (Section~\ref{common-definitions-and-reference-classifiers}). To study the tasks within an occupation or work outside it, researchers would need to know users' occupations, through voluntary reporting (\hyperref[box:3]{Box~3}) or controlled access. Even then, a request for help with a task does not show whether the user could have done it without AI. Establishing this would require a comparison with similar workers who lack access to AI, as in an experiment.

For controlled research access to be possible, contracts would have to permit research use, and there would need to be secure-access infrastructure at statistical agencies and accreditation pathways for researchers. The architecture as a whole would also need coordination and hosting, two institutional functions that could be housed together or separately (Section~\ref{a-framework-for-collaboration}). A coordinating body would develop and maintain the reporting standard, including the classifiers that each developer would run on its own conversations and the methods used to evaluate them. An independent methodological panel would advise it and review the evidence on the reliability of inferred measures. A host institution would be responsible for governing and administering controlled research access.

An alternative to each developer classifying its own conversations would be to pool samples from every developer and analyze them with a common tool, as \textcite{Levine2026} proposes for a first exercise limited to consumer chat. Regular statistics, however, would be just as consistent if the same classifier were run inside each developer's systems, with the same model and the same rules for sampling and preparing conversations. This would keep conversations within those systems, and it could extend to enterprise use where contracts permit. Pooling is better suited to exploring uses that existing taxonomies miss, and a small pool of contributed conversations would help where developers cannot run a common classifier (Section~\ref{validation}).

\subsection{Public Reporting Core}\label{public-reporting-core}

\subsubsection{Reporting Unit and Activity Measures}\label{reporting-unit-and-activity-measures}

\textbf{Reporting unit.} Usage data releases should cover a specific service line in a single deployment mode, for a defined reference period. A service line is a specific developer product, such as a chatbot, an AI search product, a first-party API, or a standalone coding agent, while the deployment mode distinguishes between consumer and enterprise use. The interface is the route by which users reach a service line (for example, via a web, desktop, or mobile app, or via a command line), and each release should state which interfaces its figures cover.

Two current practices show why service-line reporting matters. ATLAS pools three services in a single set of occupational statistics (Section~\ref{distinguishing-work-from-non-work-usage}), although its authors recognize that interactions on the three may differ in important ways \parencite{iscenko2026atlas}. Anthropic likewise combines Cowork sessions with chat in its published series \parencite{MassenkoffCadences2026}. Pooled statistics of this kind are of limited value for comparison with the statistics for a single service line.

\textbf{Agentic use.} Conversational and agentic use cannot be distinguished by product: in the week before June 11, 2026, 60 percent of Codex turns and 22 percent of ChatGPT turns invoked at least one external tool \parencite{johnston2026codex}. Developers should therefore report two shares for each service line. The first is the share of conversations in which the model takes at least one action beyond generating text, such as calling a tool, editing a file, running code, or using a browser. In some products, searches are carried out by default, which will increase this share.

While a call to read a file would count toward the first share, a call to write to a file in the user's workspace would count toward both. The second share covers conversations in which a tool was called to make a change outside the conversation, including sending a message or submitting a form, whether or not the change is confirmed; calls that only retrieve information do not count toward it. Provided developers distinguish calls that act from calls that only retrieve information, including searches, and state how they treat calls whose effect is unclear, both shares could be calculated from logs without a content classifier.

Neither share gives a count of workflows. Until a definition is agreed (Section~\ref{measuring-agentic-ai-use}), developers should report workflow counts only where they document the definition used, and these counts should be treated as experimental.

\textbf{AI search.} Search products complicate the unit of observation. A search engine can show an AI-generated response to an ordinary query without the user opening a conversation, as well as hosting conversations; ATLAS, for example, covers conversations in AI Mode but not AI Overviews \parencite{iscenko2026atlas}. Alongside a statement of which of these they cover, releases should explain how follow-up queries are grouped and report each query and its AI response as a single observation, separately from conversations.

\textbf{Totals.} Most releases give shares, and few give totals (Section~\ref{comparability-across-platforms}): the numbers of conversations, messages, tokens, active users and, where a developer has defined them, workflows. While shares give some indication of how the composition of usage is changing, totals are needed to measure growth in overall activity and to calculate the corresponding counts, so these are the most pressing addition to current releases. Totals may also change because the product has changed: an increase in token counts, for example, may reflect longer reasoning by the model or more calls per task by an agent, with no increase in the work users bring to the platform. Such product changes should be documented alongside the series.

There is a commercial reason for some reluctance to publish totals. At the level of a service line within a country, a developer's figures come close to revealing its market share. The proposed standard would distinguish what developers report to the coordinating body from what becomes public. Each would supply the body with totals by service line and country, in confidence where needed, for the body to combine and publish where the measures are additive. The body could also use these totals to weight developers' task shares and publish combined shares, where the underlying classifications are comparable (Section~\ref{validation}). Developers could publish their own totals or, if unwilling to disclose them, should show growth through an index, as \textcite{ChatterjiOrg2026} do for ChatGPT Enterprise output tokens, taking June 2025 as the base.

In cases where only two developers contribute to a combined total, each can calculate the other's confidential figure by subtracting its own from the total. With a few contributors this calculation may still be informative, and where one developer accounts for most of the activity, its figure can be closely approximated by the total itself.

A useful precedent here is the minimum frequency and dominance rules that statistical agencies apply to aggregate tables \parencite{Hundepool2026}. For each cell, the coordinating body would need to establish how many developers contributed and what share the largest accounted for, publishing at a coarser level if the number fell below a specified minimum or the share exceeded a specified maximum. Little would be gained by aggregating further where a single developer accounts for most of a country's activity. The body would then have the same recourse as an individual developer, publishing the combined series as an index against a base period.

Combined figures could also reveal confidential information when read alongside developers' own releases. The combined share for each task is a weighted average of the individual developers' shares, and the weights are their shares of total activity. A reader who has both the combined and the individual task shares may therefore be able to recover the weights. Even where developers publish indices, a few periods of combined totals may suffice to recover individual levels. Preventing either disclosure would require sufficient rounding or perturbation of the combined figures by the coordinating body. The same applies to a combined index, from which market shares could be recovered over a number of periods.

\textbf{Coverage and definitions.} The relevant population for a total or an index is all activity on the service line during the reference period, even if the developer analyzes only a sample. Releases should state what proportion of activity, if any, was excluded for contractual, technical, or other reasons. Some totals will have to be estimated. In the case of work-related conversations, for example, a developer that classifies only a sample would use the results to estimate the number across the service line, and where contracts bar some accounts from classification, this estimate covers only the remaining activity unless the developer states what it assumes about those accounts. Samples would be drawn under rules set by the coordinating body, and each release should describe the design, give the sample size, and report standard errors that account for how the sample was drawn.

Developers could publish totals before common definitions are agreed, documenting their own definitions and specifying the units used (requests and tokens for an API, for example, rather than conversations). This would show whether activity on their platforms is growing. Comparison or aggregation across developers would have to await agreement on what constitutes a conversation, a message, an active user, and a workflow.

The active user most needs a common definition. User counts are the closest that usage data come to a measure of adoption, but they count accounts, not people. Several people can share an account, and one person may have several. One account might represent an individual on one platform but a whole team or an automated service on another. People who are not signed in have no account at all: in its weekly user totals, OpenAI's NBER study counts them by browser cookie, so a person who uses two devices in the same week is counted twice \parencite{Chatterji2025}. On a common definition, which would have to cover such users, each developer would report daily, weekly, and monthly active users, averaged over the reference period, giving comparable measures of how widely each service is used and, set against activity totals, how intensively.

As an experimental measure, each developer would also report the number of users with at least one work-related conversation in the period, estimated from a sample of users where it does not classify all traffic. Unlike an extrapolation from the work share of usage (Section~\ref{comparability-across-platforms}), this estimate counts users directly. Its tendency to overcount becomes more pronounced the more conversations users have, since a single mistaken classification can qualify someone as a work user. Developers should also give a count that takes the classifier's false-positive rate into account.\footnote{The second count would include only users whose work-related conversations exceed, at a stated confidence level, what the classifier's false-positive rate alone would produce, given how many conversations they had. It misses users who seldom use the service for work, so the two counts together show how far the figure depends on the rule. Neither is a bound, since the classifier may misread some users' conversations repeatedly. Where a sample of users reports whether they used the service for work in the period (Section~\ref{validation}), both counts could be tested against their answers.}

\textbf{Summing across developers.} Although common definitions would allow comparisons across developers, only some figures could be added together. In the case of activity counts, this would require consistency in the unit of observation, its boundaries, coverage, and accounting rules. Since two parties may observe the same activity, as when a cloud platform hosts a developer's model or one product uses another developer's API, the rules would need to specify which party reports it to avoid double counting. Token totals require additional caution because tokenization and accounting conventions differ: Anthropic's token measure, for example, covers text processed and generated, including the model's internal reasoning \parencite{MassenkoffCadences2026}, whereas \textcite{ChatterjiOrg2026} report output tokens. Token counts should therefore only be summed once these conventions are harmonized. Since several platforms or workflows may be used for one economic task, combined totals would give cumulative observed AI activity without identifying the number of distinct tasks. Also, neither totals nor shares indicate what proportion of the work in a task or occupation is done with AI. While employment figures allow usage per worker to be calculated, estimating this proportion requires data on the work itself, such as hours spent on the task, and conversion of usage to the same unit.

Users and firms, unlike activity counts, are not additive. Since individuals or firms may have accounts on several platforms, they would be counted more than once in a summed total; no individual developer observes the extent of overlap across platforms. Deduplicated totals would require matching identities across developers' records: a statistical agency can do this for firms under firm-level linkage, but no part of this framework matches individuals across developers.

Despite these limitations, user counts could provide a rough proxy for adoption, the proportion of a country's population that uses AI in a given period, if clearly labeled as experimental. Google and Microsoft already publish country estimates based on adjusted data of their own \parencite{AbiRafeh2026,MicrosoftAIDiffusion2026Q2}. The coordinating body could produce similar estimates from several developers' counts, applying the same disclosure rules as for combined totals. Household surveys that ask which AI services respondents use would allow an adjustment for overlap (Section~\ref{the-role-of-governments-universities-and-statistical-agencies}). Each estimate should state which services it covers and, where there are no such surveys, the overlap it assumes. Where surveys measure adoption directly, user counts for a similar period of use could also help update the estimates until the next wave.

\subsubsection{Aggregation Levels}\label{aggregation-levels}

AI usage data can be aggregated at several levels of granularity: national, national $\times$ industry, regional, regional $\times$ industry, and firm level. The advantages of the finer levels are that they can better represent differences between regions, industries, and firms, and they can provide more variation for research; disclosure risk rises with granularity, however, which confines the finest levels to controlled access.

Firm-level data are particularly valuable, though they cannot be made public: they can be linked to employment, wage, or hiring records, and research using them can go further than other usage studies in controlling for firm characteristics, such as sector or prior use of technology, that may be correlated with AI adoption and its effects. National statistics, on the other hand, are relatively safe to publish but say nothing about the variation between regions, industries, and firms that interests many researchers. Between these extremes, the public reporting core should offer only a few consistent breakdowns within each country, each by a single characteristic, giving figures by task, for example, in one table and by language in another. Combining detailed characteristics can narrow a cell down to so few firms that an individual firm's usage becomes apparent. This is a particular concern for regional tables by industry or firm size and for tables that distinguish firms by size within an industry. \hyperref[tab:3]{Table~3} summarizes the options.

\afterpage{%
{\small
\phantomsection\label{tab:3}%
\begin{longtable}{>{\raggedright\arraybackslash}p{(\columnwidth - 10\tabcolsep) * \real{0.16}}>{\raggedright\arraybackslash}p{(\columnwidth - 10\tabcolsep) * \real{0.19}}>{\raggedright\arraybackslash}p{(\columnwidth - 10\tabcolsep) * \real{0.26}}>{\raggedright\arraybackslash}p{(\columnwidth - 10\tabcolsep) * \real{0.18}}>{\raggedright\arraybackslash}p{(\columnwidth - 10\tabcolsep) * \real{0.21}}}
\multicolumn{5}{@{}p{\linewidth}@{}}{\tabletitle{Table 3: Aggregation options for AI usage data}}\\
\tabtop
\rowcolor{TableHeader}\textbf{Level} & \textbf{Research applications} & \textbf{External data sources that can be matched} & \textbf{Potential for public reporting} & \textbf{Key limitation} \\
\tabmid
\endfirsthead
\multicolumn{5}{@{}p{\linewidth}@{}}{\tabletitlecont{Table 3 (continued)}}\\
\tabtop
\rowcolor{TableHeader}\textbf{Level} & \textbf{Research applications} & \textbf{External data sources that can be matched} & \textbf{Potential for public reporting} & \textbf{Key limitation} \\
\tabmid
\endhead
\tabbottom
\endfoot
\tabbottom
\endlastfoot
\textbf{National} & How quickly AI use is growing and how countries compare & National labor force and macroeconomic statistics, national job postings and training enrollments data & High & No information on differences within countries \\
\tabsep
\textbf{National $\times$ industry} & Which industries are making greater use of AI & Employment, wages, and job postings by industry & Medium to high depending on disclosure risk & Industry is rarely known for users of personal accounts \\
\tabsep
\textbf{Regional} & Where AI use is concentrated and how it spreads geographically & Employment, wages, job postings, and training enrollments by region & Medium; feasible for sufficiently large cells & Regional differences may be due in part to the local industry mix \\
\tabsep
\textbf{Regional $\times$ industry} & Differences in AI use within an industry across regions & Regional statistics broken down by industry & Preferably under controlled access & Some cells may contain very few firms or users \\
\tabsep
\textbf{Firm level} & How firms use AI and whether their use is associated with changes in hiring, wages, and skill requirements & Confidential payroll, hiring, and administrative records; published company financials & Not suitable for public release & Linkage to confidential official records requires contractual permission and secure research facilities \\
\end{longtable}
}%
}

Regional figures show the tradeoff between detail and disclosure risk. Anthropic's monthly release gives task shares for US states but omits any cell that falls below a minimum sample size, so it names few tasks in the smallest states \parencite{AnthropicMonthly2026}. Regular publication adds a further risk: where cells contain few firms, changes between quarters may reveal the entry or exit of a firm even if neither release alone would disclose this information. Suppressing cells or adding noise reduces this risk, although at some cost to the detail and precision of the tables.

Disclosure rules are needed for every published table, not only regional ones, and those that developers currently use protect different things. OpenAI adds calibrated noise to each Signals release, which limits what can be learned from any one message \parencite{OpenAISignalsData}. ATLAS discards any cluster of conversations from fewer than ten users, which reduces the risk of identifying users \parencite{iscenko2026atlas}. \textcite{Counts2026} publish aggregates only if they include at least five users from at least five enterprise customers, which reduces the risk for firms as well. Common disclosure standards set by the coordinating body should therefore specify whose contribution each rule protects (a message, a user, or a firm), so that releases can be compared.

\subsubsection{Common Definitions and Reference Classifiers}\label{common-definitions-and-reference-classifiers}

Comparability rests on two building blocks: shared definitions of activity and comparable classification procedures. Both require agreement across developers. The first building block would be a small set of dimensions for which all participating developers would use the same definitions, reference period, and reporting format. Relevance has to be balanced against feasibility, so the public reporting core should begin with a limited set. This would cover country of use (and, where disclosure risk permits, subnational region), task or activity categories at the IWA level, also aggregated to GWAs, the proportion of work-related use (based on a common definition), the language of interaction, and the mode of use (how the user and the model divide the work; the coordinating body would set the categories). The dimensions that depend on a classifier (task, work-related use, and mode of use) would start as experimental metrics (Section~\ref{validation}). As definitions mature, there are also many other dimensions that the coordinating body could consider, including occupational categories tied to voluntary reporting, agreed definitions of workflows, and the quarter in which the account was opened, so that usage could be followed within sign-up cohorts.

Even if developers agree on a taxonomy, there is still considerable scope for them to classify the same activity differently, since their prompts or classification rules may differ. The second building block would therefore be a set of fully specified reference classifiers, one for each dimension requiring classification. The coordinating body would design and own them, and developers would run them on their own systems when preparing releases. Alongside the main task classifier, separate classifiers would distinguish work from non-work use and identify the mode of use. The first of these should include a category for conversations whose purpose is unclear, so that they are not mistaken for work that fits no IWA.

A request to explain how to perform a task illustrates one choice facing the designers of a classifier, since the user's goal and the model's action may warrant different labels. Microsoft's studies classify each separately, assigning every IWA that applies. Each instrument would specify these choices, including whether to allow multiple labels, together with the unit, prompt, schema, and model. Whole conversations, already used by Anthropic and Microsoft, are a natural unit for chat given that even OpenAI's message classifiers consult earlier turns (Section~\ref{comparability-across-platforms}).

The task classifier would work in two steps, as Anthropic's June 2026 classifier does when it selects a DWA before a task \parencite{MassenkoffCadences2026}. Every developer would run the first step, which assigns an IWA: the level at which the public reporting core would publish, at which OpenAI and Microsoft already classify, and to which Anthropic and Google now aggregate their results (Section~\ref{comparability-across-platforms}). The second step would choose among the task statements that O*NET links to that IWA. Because finer distinctions are harder to draw, and ATLAS found accuracy to be lower at its most detailed levels \parencite{iscenko2026atlas}, this step would be optional at first, with experimental status, so that developers that now classify at the IWA level could add it later. They could begin by applying it periodically to a random sample of work-related conversations.

In assessing how well the taxonomy keeps up with changes in work, it is important to distinguish between activities that cannot be assigned to an IWA and those that can be assigned to an IWA but cannot be matched to any of its tasks. The latter are of particular interest since most new tasks will still fall within an existing IWA. Both steps should therefore allow for a residual category, the share of which should be reported (for the second step, as a share of the conversations that reached it). Also, since classifiers may assign a disproportionate share of usage to a few generic activities, such as editing documents (Section~\ref{measuring-occupation-from-usage-data}), releases should give the shares in the ten largest categories and in those identified as generic by the coordinating body. This would not prevent such concentration, but would allow it to be compared across developers and over time (see Section~\ref{validation} for a further check). GWA shares should accompany IWA shares since misclassification between IWAs within a GWA does not affect the GWA share, although similar IWAs can belong to different GWAs, and OpenAI's annotators agreed no more closely on GWAs than on IWAs \parencite{Chatterji2025}.

Ideally, the prescribed model would have open weights, since others could then inspect it and repeat the classification using the same version. Developers may not be able, however, to run an outside model inside privacy-preserving pipelines such as Anthropic Insights or OCTO, which use the developer's own models \parencite{iscenko2026atlas,tamkin2024clio}. In these cases, developers could use their own models with the agreed unit, prompt, and classification schema, although each model would need to be compared with the prescribed one since differences in classification could otherwise be attributed to differences in usage (Section~\ref{validation}).

Each version of a reference classifier should be clearly identified and any changes documented. Where possible, releases should give separate validation results by platform, language, and major deployment mode.

O*NET is the natural starting point for the reference taxonomy. Every developer that maps usage to a public taxonomy currently uses it, it describes roughly 1,000 US occupations for the US Department of Labor, and its tasks link to the SOC codes under which US employment and wage statistics are published \parencite{BLSWages2026,ONETDatabase2026}; for non-work activity the ATUS lexicon is the natural counterpart (and ATLAS has shown that it can absorb usage data at scale; \cite{iscenko2026atlas}). The taxonomy will also need to keep up with changes in the technology. Since O*NET is updated through regular database releases, the standard would classify against a fixed release and then move to each new one, keeping a record of what has changed.\footnote{If O*NET fell too far behind, the coordinating body would need to adopt another taxonomy, with a published crosswalk. Newer inventories are not yet an alternative: TaskNet covers six occupations so far, and its authors present it as a complement whose task statements can enter O*NET's existing review process \parencite{WangTaskNet2026}.}

However, O*NET and ATUS are both US instruments, and a standard anchored on them would build a US frame into international reporting. The international occupational standard is the International Standard Classification of Occupations (ISCO-08) of the International Labour Organization (ILO) \parencite{ILO2012}. The European Commission's classification of European Skills, Competences, Qualifications and Occupations (ESCO) extends it with more detailed occupations (each mapped to one ISCO-08 unit group) and a separate pillar of skills and knowledge concepts \parencite{ESCO}. Until December 2026, none of the releases reviewed here reported usage according to ISCO or ESCO; ATLAS 2.0 now converts its US occupation codes to ISCO-08 through the official crosswalk (splitting usage equally where an occupation maps to several groups) and compares usage with national employment in 135 countries \parencite{AbiRafeh2026}. As a transcript records an activity rather than a job title, usage data map more readily to task and skill concepts than to occupational groups. Whether and how the reference taxonomy should be aligned with ISCO groups and ESCO skills is an open question, which the coordinating body would need to take up with the ILO.

Chat data should be the initial focus, since the methods for classifying them are the most mature and conversations take a broadly similar textual form across platforms. Agentic systems could follow, though their traces (encompassing tool calls, file edits, and browser actions) vary more substantially across service lines, and it may be difficult to adapt a common classifier to them without first having a standardized representation of workflows.

\subsubsection{Validation}\label{validation}

Publications on AI usage combine directly observed and inferred metrics. The former include activity counts, system metadata, and records of model actions generated within developers' systems, while the latter involve classifications, such as of a conversation's task or its relation to work.

For researchers and policymakers reading a table, there may be little to distinguish the apparent reliability of an inferred figure from that of an observed one. Many inferred figures are nevertheless somewhat uncertain or measured with error: some are estimated from a sample, while others are based on rough classifications. Every inferred metric should therefore be assigned a status: validated, or experimental where its methodology remains under development. Some experimental metrics are useful and would be worth presenting on their own, but the label makes clear the limits of the interpretive weight they can bear. Validation of the reference classifiers could proceed in three ways.

\begin{enumerate}[label=(\arabic*), leftmargin=2.2em, itemsep=4pt, topsep=4pt]
\item \emph{Human annotation comparison.} Human annotators label a sample of conversations not previously seen by the classifier, and their judgments are compared with the classifier's. Annotators generally have only the information that the classifier has (Section~\ref{distinguishing-work-from-non-work-usage}), so high agreement may show only that the classifier reproduces their inference, rather than that either is correct. For tasks, annotators do not agree closely even with one another. Cohen's $\kappa$ between annotators assigning IWAs was no more than 0.37 in OpenAI's validation, where each message received one label, and about 0.51 in Microsoft's, where several could apply. Both studies point to ambiguity in how activities map onto IWAs \parencite{Chatterji2025,tomlinson2025working_with_ai}, so for some requests a task classifier may have no single correct label to match. ATLAS reports closer agreement on broad occupation groups (0.66) but gives no figure for finer levels, where its authors consider such statistics unreliable \parencite{iscenko2026atlas}.

\item \emph{External ground truth.} The strongest form of validation compares inferred labels with a source that records the relevant attribute directly, such as a user's self-reported occupation or a match to employment records under controlled conditions. These sources may contain information missing from the exchange. Anthropic's survey is one such source, since it links the occupations that respondents report to their usage \parencite{MassenkoffCadences2026}; its linked data, which include respondents' Claude Code sessions, would allow a test of occupation classifiers such as the Claude Code study's \parencite{HitzigAgenticCoding2026}. Since the occupational data are provided voluntarily, this exercise would establish how accurately the classifier identifies respondents' occupations, although its accuracy may differ for nonrespondents. Selection of this kind is less of a problem with administrative employment records, which may cover a much larger proportion of the relevant population. However, there may still be differences between users whose accounts can and cannot be matched, and the records may be outdated or lack information on secondary or informal employment.

\item \emph{Synthetic ground truth.} In ATLAS, a language model generates conversations for a given set of categories in the taxonomy, which allows the authors to assess how often the classification procedure assigns a conversation to the category for which it was generated \parencite{iscenko2026atlas}. One advantage of this approach is that a large number of conversations can be generated across a wide range of categories and, since the intended category is known, it is relatively straightforward to assess the accuracy of the classification. This is particularly useful for taxonomies with thousands of categories, where it would be impractical to label sufficient conversations by hand, and allows the categories that are commonly confused to be identified. However, there may be biases in either direction since the conversations are generated by a model. For instance, the model may provide more context than users generally do, or use language that makes classification particularly easy for a model from the same family. The extent of this bias can only be fully assessed by examining actual conversations on a large scale \parencite{iscenko2026atlas}. In other cases, a generated conversation may fit another category better, which makes the test more difficult. Using a different model to generate the conversations might eliminate the shared cues, but differences from actual conversations would remain, so synthetic tests can complement tests on real traffic but not replace them.
\end{enumerate}

Since developers alone have access to the conversation data, they have so far validated their own classifiers, and few report enough detail for others to repeat the exercise. The most extensive tests are those of ATLAS, which reports accuracy on synthetic data at each level of the official taxonomies used, agreement among three in-house annotators with and without the model as a fourth rater, and human approval of the model's labels \parencite{iscenko2026atlas}. Even in this case, the authors assess the reliability of their own methods.

One way to make the oversight of validation independent, while keeping conversations within each developer's systems, would be a federated approach. The coordinating body or methodological panel would provide common evaluation code, which developers would run in their own secure environments, and would oversee both sampling and evaluation. Developers would release only results that passed disclosure checks, such as accuracy scores, confusion matrices, and breakdowns by language or deployment mode.

A further question is where to obtain the labels against which to test the classifiers. OpenAI and Google kept human raters away from their own users' conversations and had them label WildChat conversations instead \parencite{Chatterji2025,iscenko2026atlas}. On a platform's own traffic, users could answer optional questions about a conversation's purpose or their occupation. Their answers could test the work classifier, if the question follows the standard's definition of work, and any classifier of occupation, without anyone reading the conversations. For the task and mode-of-use classifiers, that leaves synthetic conversations and conversations that users agree to contribute for annotation.

Two further checks on the task classifier need no reading of conversations. Where a user's occupation is on record, the shares of labels falling on generic activities, on the user's own occupation, and on other occupations \parencite[as in][]{ChinRichmond2026} show how much occupational content the labels carry. Published task shares can also be set against task-level worker surveys \parencite{BickSchumacher2026}, though the two would differ even with perfect classification (Section~\ref{measuring-occupation-from-usage-data}).

Conversations contributed voluntarily, together with directly recorded information such as the user's occupation or the purpose of the conversation, should form the basis of a shared public benchmark, against which all classifiers could be tested on the same data. How well a classifier performs on a platform's own traffic cannot be established from its benchmark score, since this traffic may differ from the conversations contributed. Also, validation on one service line or deployment mode need not hold for another, so private samples specific to each platform would still be needed.

Within the public standard, any upgrade from experimental to validated should be decided by the coordinating body on the advice of the methodological panel, separately for each developer's implementation of a measure. Such upgrades should also be contingent on published criteria, namely: a stable and documented methodology; validation scores exceeding predetermined thresholds; reproducible performance on a common public benchmark; and independent oversight of the prescribed evaluation within each developer's systems. These thresholds would need to vary by metric, as a basic work/non-work classifier could not reasonably be judged by the same standards as a precise mapping onto O*NET tasks. For attributes that lie outside the exchange, such as the user's occupation or whether a request was for work, the criteria should include a test against external ground truth. Where little such evidence exists, as for tasks, releases should state what the validation rests on. Given how far annotators disagree about tasks, task shares may remain experimental for some time. Validation should report false-positive and false-negative rates (for classifiers with many categories, the confusion matrix) and not accuracy alone, since these can be used to adjust published shares for classification error, provided the validation sample resembles the traffic being classified; adjusting user counts also requires knowing how far errors recur for the same user.

Validation does not by itself make figures comparable, since two models can both meet these criteria and still produce different shares. When Anthropic reclassified the same data with an earlier version of its model, for example, the share of conversations labeled automation was 45 percent instead of 49 percent \parencite{AnthropicIndexGeo}. If a developer uses its own model, the prescribed model should therefore also be run on a sample of its traffic or, where that is not possible, the two compared on contributed conversations. The developer should report how far the shares differ after adjustment for classification error. Its figures could still be published if the shares differed by more than a limit set by the coordinating body, but should not be compared or combined across developers.

Comparability is not guaranteed even where developers run the same model, since it may make more errors on one platform than on another. Two platforms where work makes up the same share of use could then report different shares. As far as the validation evidence allows, the coordinating body should therefore consider whether differences in error rates could explain the differences between developers' published shares, and say so where they could.

\subsubsection{Representativeness Statements and Calibration}\label{representativeness-statements-and-calibration}

While validation is about whether a metric accurately describes usage on a specific platform, representativeness is about whether that platform reflects a broader population or economy. Developers should therefore specify in each release the slice of usage covered (all, work-related only, or non-work only) and its scope (the activity they observe, or a calibrated estimate for a wider population). ATLAS already draws on external data to adjust its cross-country figures for Google's market penetration (Section~\ref{representativeness}). The standard would add the documentation that researchers, statistical agencies, or governments need to check and reproduce such adjustments.

Platform figures can be adjusted to describe either all users of AI or workers. An estimate for all users of AI requires at least each platform's share of AI use. For adoption figures this is its share of users, which the ATLAS adjustment approximates; for task shares it is its share of the activity classified, such as work-related conversations.

An estimate for workers depends on the question. One question is how much the average worker uses AI. Workers who do not use it count as zero, so the answer is the share of workers who use AI multiplied by their average use across all services. A representative survey can supply the first figure, but one platform's records cannot supply the second, since its users may also use other services and users of other services may differ from them.

Another question is what workers who use AI do with it. Platform figures could be reweighted, the standard survey procedure, so that the composition of a platform's work users matches that of all workers who use AI on characteristics recorded for both. That composition is known only from surveys that also ask about AI use (Section~\ref{the-role-of-governments-universities-and-statistical-agencies}). Benchmarks for the whole workforce are easier to obtain, from the CPS and the American Community Survey in the United States and national labor force surveys elsewhere, but they include workers who do not use AI. Matching to them would in effect assign these workers the usage of current adopters with the same observed characteristics. This would describe what use might look like if everyone adopted AI and used it as current adopters do, although the circumstances shaping its use may differ between early and late adopters.

What is generally lacking is equivalent information on the characteristics of each platform's users. Each release should therefore describe the population it covers, how any sample was drawn, and how the characteristics of the sampled activity compare with those of all activity within its scope. Developers collect data on some characteristics for every account, such as country and account type, or for every conversation, such as language, and a release can compare its sample with all activity on these. Developers mostly do not hold the worker characteristics that labor force surveys record, such as education, occupation, and industry; these have to come from users themselves, through optional questions in the product or surveys of users. Characteristics that users report voluntarily are a weak basis for reweighting unless they come from a designed sample with a known response rate, since respondents are unlikely to form a random sample. Anthropic's survey, which draws a random sample of users but reports no response rate, is the nearest existing example \parencite{MassenkoffCadences2026}. Developers that want their figures to describe workers who use AI should therefore survey a random sample of their own users, ask about education, occupation, and industry in the same way as the survey they are matching to, and report the response rate.

Reweighting can help correct for selection bias associated with characteristics recorded by both the platform and the benchmark survey. It cannot correct for differences that neither source records. Some workers, for example, may choose Claude over ChatGPT because they find it better suited to coding, as the difference in coding-related usage might suggest (Section~\ref{representativeness}). Even among workers of the same age, education, and occupation, those using Claude may then bring different tasks to AI than those using ChatGPT. Following the first ATLAS release, developers should publish adjusted and unadjusted figures side by side, clearly labeling each series.

\hyperref[box:3]{Box~3} brings the elements of Sections~\ref{reporting-unit-and-activity-measures}--\ref{representativeness-statements-and-calibration} together into a public reporting standard for frontier AI developers, who produce the most important usage analytics and are the parties to whom the Delhi commitments are addressed.

\afterpage{%
\begin{paperbox}[top=10pt, bottom=4pt, before upper={\setstretch{1.16}\setlength{\parskip}{3pt plus 1pt}}]{Box 3: Elements of a Public Reporting Standard for AI Usage Statistics}
\phantomsection\label{box:3}%

\boxpoint{1. Reporting unit and coverage.} Each release should cover a particular service line, deployment mode (consumer or enterprise), and reference period (initially a calendar quarter). Developers should state which interfaces their releases cover (e.g., web, desktop, and mobile applications, or command-line tools). They should explain what activity has been excluded as well as the proportion of overall usage this represents. If figures are estimated from a sample, the sample should be drawn under the coordinating body's sampling rules, and the release should give its size and design, along with standard errors.

\boxpoint{2. Activity measures.} Developers should publish classified shares along with figures on the total volume of activity, or an index where they are unwilling to make their totals public. The measures should include:
\begin{itemize}[leftmargin=1.5em, itemsep=1pt, topsep=2pt, label=--]
\item total numbers of conversations, messages, API requests, and tokens, as applicable, within the scope of the release;
\item daily, weekly, and monthly active-user counts, averaged over the period;
\item the number of users with at least one work-related conversation in the period, with a second count that allows for classification error (experimental);
\item the share of conversations with at least one action beyond generating text, and the share in which the model called a tool to make a change outside the conversation, whether or not the change was confirmed;
\item the number of workflows, where the developer documents its definition (experimental).
\end{itemize}
Developers would report totals and user counts to the coordinating body, in confidence where necessary. Until common definitions of conversations, messages, and active users are agreed, releases should specify the definitions used. Once they are agreed, the body would publish combined totals or an index for measures that can be summed, and combined shares where developers' classifications are comparable (Section~\ref{validation}), indicating which developers and service lines are included and recording changes in coverage as breaks in the series.

\boxpoint{3. Validated and experimental status.} On the methodological panel's advice, the coordinating body would determine the status of each measure. Inferred measures should carry experimental status until they satisfy the validation criteria in Section~\ref{validation}, as should workflow counts until developers agree on a definition.

\boxpoint{4. Standard public breakdowns.} The public reporting core should provide statistics on:
\begin{itemize}[leftmargin=1.5em, itemsep=1pt, topsep=2pt, label=--]
\item geography (country and, subject to disclosure risk, subnational region), with a statement of how location is assigned;
\item whether use is work-related, non-work-related, or of unclear purpose;
\item activities for which AI is used (initially using O*NET Intermediate Work Activities, also aggregated to Generalized Work Activities, for work and the American Time Use Survey (ATUS) activity lexicon for non-work);
\item language of interaction;
\item mode of use.
\end{itemize}
As common definitions and reference classifiers become available, developers should incorporate them into their releases (Section~\ref{common-definitions-and-reference-classifiers}). One important feature of the task statistics is that they should show the proportion of usage that the classifier assigns to no category and the proportion in the ten largest categories and in categories listed as generic. Each table should state the denominator of its shares (work-related conversations, say, or all conversations), and totals should be reported on the same basis, so that shares can be converted into counts. For a given country, separate tables showing usage by task, language, and so on would generally suffice for the core. These characteristics can be combined in more detailed tables where disclosure risks are sufficiently low.

\boxpoint{5. Additional enterprise statistics.} For enterprise customers served directly, developers have information on the customer's industry and firm size. Where contracts permit statistical use of these data, developers should publish separate breakdowns of enterprise usage by industry and firm size, subject to disclosure rules.

\boxpoint{6. Voluntarily collected and inferred user attributes.} Beyond the five core dimensions, developers could invite users to provide information about their occupation, the purpose of a conversation, and demographic characteristics. Reported occupations should be recorded using a standard taxonomy (such as SOC or ISCO-08), and the results published in aggregate form.

Developers should explain how the users invited were selected and report the response rate. Where suitable external data are available, developers should use them to examine how representative respondents are of the target population.

Characteristics inferred from content, such as gender inferred from names or occupation inferred from conversation text, should initially be treated as experimental measures.

\boxpoint{7. Representativeness statement.} Developers should indicate in each release whether the figures have been calibrated to a wider population or refer only to the platform, and whether all, only work-related, or only non-work activity is included. Where sampling is used, the composition of the sample should be compared with that of all activity covered in terms of country, account type, language, and other observable characteristics. Adjustments using external data should be documented and both adjusted and original figures published together.

\boxpoint{8. Methodology and changelogs.} Developers should document their methods and report the available validation evidence, including any comparison with the prescribed model, in sufficient detail for independent review. Each release should record any changes to definitions and classification pipelines, as well as product changes affecting activity counts. To preserve comparability over time, developers should recalculate earlier figures where methods or definitions have changed, or clearly mark breaks in the series.

\boxpoint{9. Disclosure control.} Developers should apply the minimum standards for disclosure control set by the coordinating body to every published cell, including protection against disclosure through changes between publications and subtraction across tables.

\boxpoint{10. Release format and deposit.} Developers should deposit each release in the coordinating body's registry on a fixed schedule following the end of the reference period, as machine-readable open data according to a consistent schema. The registry would make every release public in one place; a developer could also publish the release on its own site.

\boxpoint{Intermediaries.} Cloud intermediaries should report against a parallel set of requirements, adapted to what they can observe (Section~\ref{the-role-of-cloud-intermediaries}).
\end{paperbox}
\vspace{6pt}
}

\subsection{Controlled Research Access}\label{controlled-research-access}

The three forms of controlled access differ in the institution that would deliver them, the usage data that researchers could work with, and the external data that can be joined to them. All three trade timeliness for depth: accreditation, approval, and output review in secure environments add delay, so governments would probably need to rely on the public series for measuring changes over shorter timescales.

\subsubsection{Forms of Controlled Access}\label{forms-of-controlled-access}

\textbf{Controlled aggregate access.} The simplest form would allow accredited researchers to query more detailed aggregate data than those released publicly. This could include usage by industry within each region, as well as finer occupational and industry breakdowns. Researchers would not have access to individual- or firm-level records. One possible means of facilitating such access under disclosure control would be a single host institution in each jurisdiction. Because this form carries no confidential external data, it could also be hosted by an international organization, which would allow cross-country comparison.

\textbf{Firm-level linkage.} The second, more demanding form would use the secure research environments of statistical agencies to combine usage data with detailed confidential wage, hiring, or administrative data on labor market outcomes at the level of individual entities, subject to contractual permissions. There would be one usage record for each enterprise customer, containing information such as the firm's quarterly volume of AI use and its distribution across tasks and modes of use, but no conversation text. \textcite{ChatterjiOrg2026} already work with records like this: their primary data source is an organization-week panel of ChatGPT Enterprise usage, in which they measure messages sent, active users, and generated output tokens for each organization-week. The linkage would require a trusted third-party model, in which a statistical agency receives both datasets, links them at the record level using protected identifiers, and only makes deidentified linked data available for analysis.

The US Census Bureau already operates in this way for individuals, with Bureau staff matching person-level datasets supplied by researchers to the Bureau's own records using a protected identification key \parencite{USCensusRestrictedUse2026}. While this model has the advantage of creating a direct link between AI usage and labor market outcomes, both datasets must be brought together within a single trusted body, which generally limits the exercise to one jurisdiction.

Once the records are linked, researchers could examine how firms' quarterly AI usage relates to wages or employment. \textcite{humlum2026stillwaters} show what linkage of this kind allows: they link large-scale surveys of chatbot adoption to administrative labor market records in Denmark, and estimate precise null effects on earnings and recorded hours at both the worker and workplace levels, ruling out effects larger than 2 percent two years after the launch of ChatGPT. With access to linked data of this kind, future research could examine the hiring, salary structures, and skill profiles of firms that use AI intensively (whether mid-sized law firms that do so subsequently hire fewer paralegals, for example), over a period during which there was considerable variation in firm-level uptake (as \citeauthor{ChatterjiOrg2026}, \citeyear{ChatterjiOrg2026}, document among US public companies). Such designs should only be seen as suggestive of causal effects since a firm's adoption of AI may itself reflect its hiring plans (exogenous variation in AI adoption remains scarce), but they would nevertheless support forms of analysis that cannot be conducted using public aggregates alone.

\looseness=-1 National statistical offices hold the confidential labor market data against which usage would be set, and they generally cannot send these data abroad. To try to tackle this issue, a distributed model could be used, in which the data stay in each country, the same code runs on each country's linked data, and only harmonized aggregates are returned, so they can be compared across countries. The OECD's microBeRD project works in this way for business R\&D microdata \parencite{Appelt2022MicroBerd}, and offers an analogy of method. While this yields comparable country-level results, it cannot support analysis that requires record-level linkage across borders (such as following a firm that operates in several countries).

\textbf{In-house execution.} Under the third form, accredited researchers' code would run inside the developer's own systems and only disclosure-controlled outputs would leave. It is the only one of the three forms that reaches conversation and workflow records. The federated evaluation of Section~\ref{validation} works on the same principle, and the pilot Anthropic reported in August 2026 came close to it: outside teams designed the studies and Anthropic ran them on its own systems (Section~\ref{the-role-of-frontier-ai-developers}). Individual-level linkage of consumer accounts to employment records, as in the data clean room that \textcite{Chatterji2025} used, is more sensitive still, and belongs under this form or in a clean room that the developer arranges itself.

\subsubsection{External Data and Methods Development}\label{external-data-and-methods-development}

\textbf{External data.} \hyperref[tab:3]{Table~3} shows which external data can be joined to each kind of usage table. How sensitive those data are determines where the joining can take place. Data that are already published (time-use surveys, published firm financials, and official labor force statistics) are not subject to disclosure control and bring no access rules of their own: they can be joined to the public releases directly, and to more detailed usage tables wherever those tables are held. The same is true of job postings, although the larger datasets usually have to be licensed, as would privately held data such as payroll records. A developer can also join published data to its own firm-level records, as \textcite{ChatterjiOrg2026} did when they matched ChatGPT Enterprise accounts to Compustat financials and published aggregate statistics. Confidential official microdata (tax, census, and social insurance records), on the other hand, can only be joined with usage data via the trusted third-party model of firm-level linkage, and researchers would have to apply for access to these data (\hyperref[box:4]{Box~4} gives the US case).

These external datasets can each help to answer questions that cannot be answered using transcripts alone. Job postings provide information on the roles employers are recruiting for and the skills they seek. Comparing these data with AI usage by task could reveal which tasks performed with AI are becoming less common in job advertisements and which are increasingly in demand. Education and training data (e.g., course enrollments, certifications, and apprenticeship starts) show what is being taught, and so whether training is keeping pace with these changes. Online freelance platforms record task-level demand and offered prices for the same kinds of work that chatbots perform \parencite{Hui2024,Teutloff2025}. OpenAI and Upwork have made a first comparison of this kind, for which OpenAI classified its conversations into Upwork's own categories \parencite{ChinEtAl2026Upwork}; on a common taxonomy with a published crosswalk, outside researchers could make such comparisons from public releases.

\textbf{Methods development.} Controlled access would also support work on the measurement problems of Section~\ref{limitations-of-existing-analyses-and-open-measurement-challenges}, in particular on how tasks are classified and on what interaction labels mean. The aim would not be to replace existing frameworks such as O*NET but to use conversation or workflow data, under in-house execution, to build task taxonomies from actual patterns of use, which would show where those frameworks lag behind. Early evidence suggests that some of the interaction labels that classifiers assign to conversations and workflows (such as ``augmentation'' and ``automation'') are associated with labor market outcomes (Section~\ref{separating-augmentation-from-automation}), but most have yet to be tested.

\begin{paperbox}[unbreakable, float=!htb]{Box 4: How Frontier Developers Could Report in the United States}
\phantomsection\label{box:4}%

The United States is the obvious starting point for harmonization across developers, not only because of its large user base, but also because it has a mature enterprise market and labor market statistics rich enough to be linked within secure research environments. State-level usage could be matched to the Current Population Survey, the American Community Survey, the Bureau of Labor Statistics' employment and wage data, and job postings, all of which are available at the same level. Anthropic has already shown that a breakdown of usage across all 50 states is feasible \parencite{AnthropicIndexGeo}, and now publishes one each month (Section~\ref{aggregation-levels}).

Two further steps would be particularly valuable. First, developers could report the number of customer firms and their usage by firm size, using the categories in the Statistics of US Businesses, which gives the number of firms and employees in each. Researchers could then examine how adoption of each developer's services, and usage per employee, vary across employer firms of all sizes, although customer accounts do not always correspond to firms (Section~\ref{obstacles-to-enterprise-reporting-and-linkage}). This would extend the evidence to private and smaller firms; so far, it covers US public companies, where adoption is concentrated among larger firms \parencite{ChatterjiOrg2026}. Second, where contracts permit, firm-level usage data could be linked with confidential wage, hiring, and administrative data within the Census Bureau's Federal Statistical Research Data Centers. This would support stronger research designs than public data allow, though it is a medium-term goal, subject to the obstacles described in Section~\ref{obstacles-to-enterprise-reporting-and-linkage}.

\emph{This tiered architecture is also transferable, with other countries able to pursue the same sequence to varying degrees, depending on the maturity of their statistical infrastructure, the extent of enterprise usage data available, and capacity for disclosure governance.}
\end{paperbox}

\subsection{Obstacles to Enterprise Reporting and Linkage}\label{obstacles-to-enterprise-reporting-and-linkage}

\textbf{Contractual limitations.} Most existing enterprise contracts did not specifically anticipate the use of customer data for research. As a result, confidentiality provisions often make no distinction between releasing commercially sensitive customer data and analyzing them in a secure research environment. Even under controlled access, developers would generally have to seek permission from their customers, raising the possibility that the firms that consent differ systematically from those that decline. Some research is already possible, either under existing terms or with customers' agreement, as the enterprise studies published to date demonstrate \parencite{AnthropicIndexGeo,ChatterjiOrg2026,Counts2026}. Routine reporting on a large scale, however, may require a systematic revision of enterprise contracts.

\textbf{Capturing all relevant enterprise usage.} Since firms in the same sector often obtain AI services from different developers, data from several developers would be needed to measure usage in the sector. This is also a problem for firm-level linkage, since data from one developer will understate usage in firms that use several providers. Ideally, the statistical agency would obtain data from all the developers serving each firm and link these to its labor market outcomes. However, workers may use personal accounts for work even where enterprise accounts are available, which is often referred to as ``shadow AI.'' Also, a customer account may cover several firms or only part of one, and in the case of software vendors, API traffic reflects use by their customers. Differences in coverage across firms may therefore bias comparisons in either direction. A firm for which no usage is recorded may simply be unmatched or use another provider.

\section{A Framework for Collaboration}\label{a-framework-for-collaboration}

The two tiers of Section~\ref{from-usage-data-to-research-infrastructure} depend on data and capabilities that no single institution holds. Developers hold the usage records, and cloud intermediaries hold data on the enterprise deployments hosted on their cloud platforms. Statistical agencies hold records on employment and have experience of working with confidential linked datasets, but generally have no direct relationship with developers. International organizations hold no underlying data, but can bring these actors together and coordinate standards across countries. \hyperref[tab:4]{Table~4} summarizes how the main responsibilities might be divided.

\afterpage{%
{\small
\phantomsection\label{tab:4}%
\begin{longtable}{>{\raggedright\arraybackslash}p{(\columnwidth - 6\tabcolsep) * \real{0.19}}>{\raggedright\arraybackslash}p{(\columnwidth - 6\tabcolsep) * \real{0.45}}>{\raggedright\arraybackslash}p{(\columnwidth - 6\tabcolsep) * \real{0.36}}}
\multicolumn{3}{@{}p{\linewidth}@{}}{\tabletitle{Table 4: Proposed division of responsibilities in a collaborative framework}}\\
\tabtop
\rowcolor{TableHeader}\textbf{Actor} & \textbf{Responsibilities} & \textbf{Possible examples} \\
\tabmid
\endfirsthead
\multicolumn{3}{@{}p{\linewidth}@{}}{\tabletitlecont{Table 4 (continued)}}\\
\tabtop
\rowcolor{TableHeader}\textbf{Actor} & \textbf{Responsibilities} & \textbf{Possible examples} \\
\tabmid
\endhead
\tabbottom
\endfoot
\tabbottom
\endlastfoot
\textbf{Developers and intermediaries} & Produce regular, machine-readable releases according to \hyperref[box:3]{Box~3} and deposit them in the registry. Supply totals and user counts to the coordinating body. Developers would run the reference classifiers, common evaluation code, and accredited researchers' code on their own systems; cloud intermediaries would follow parallel reporting requirements. & Frontier developers; cloud providers \\
\tabsep
\textbf{International coordinating body} & Maintain the reporting standard and registry, design and own the reference classifiers, and determine the status of measures. Set minimum disclosure standards, organize methodological audits, and establish common terms for controlled research access. Publish combined activity totals (or an index), combined task shares, and experimental national adoption estimates. & The intergovernmental members of the partnership developing the Global AI Adoption Index \\
\tabsep
\textbf{National bodies} & Agree with developers on data for their own country, which may be more detailed than the standard requires. Receive these data in confidence, publish national figures, and work with the host institution on linkage. & The US Bureau of Labor Statistics; the UK AI Economics Institute \\
\tabsep
\textbf{Independent methodological panel} & Advise on the reference classifiers and review the evidence supporting inferred measures. & Independent researchers and representatives of statistical agencies, advised by methodological leads from participating developers \\
\tabsep
\textbf{Host institution} & Provide controlled aggregate access and firm-level linkage, including researcher accreditation, secure access, and the review of outputs before release. Accredit researchers and approve projects for in-house execution. & The US Federal Statistical Research Data Centers; the UK Office for National Statistics Secure Research Service; comparable secure research environments elsewhere; for controlled aggregate access, possibly an international host such as the Development Data Partnership \\
\end{longtable}
}%
}

The funding mix will depend on the jurisdiction, and might include contributions from developers, public funding for coordination and secure-access infrastructure, and philanthropic support for independent methodological review. Developers that contribute funding should have no say over review (Section~\ref{safeguarding-the-reliability-of-the-evidence-base}).

\subsection{The Role of Frontier AI Developers}\label{the-role-of-frontier-ai-developers}

Developers need not wait for their peers before taking the most valuable step available to them, namely the publication of recurring, machine-readable releases based on \hyperref[box:3]{Box~3}. Comparison across developers requires more: common definitions and the reference classifiers of Section~\ref{common-definitions-and-reference-classifiers}, which depend on agreement and on a coordinating body. Even on its own definitions, a developer could give researchers a clearer picture of how usage on its platform changes over time than existing releases generally allow. It would publish on a fixed schedule, give shares alongside totals or an index for each service line separately, and specify what it includes and excludes. Until common definitions and classifiers are in place, it would document its own definitions and label all classified dimensions experimental, and its figures could not be compared with those of other developers.

Developers would remain free to publish analyses using their own methods, provided they distinguish these from their standardized releases. Such analyses give developers room to innovate: to test new hypotheses, and to trial metrics that they could later propose for the public reporting core. Occupation reported by users is one candidate, since a developer can collect it through its own surveys now and the core could adopt it later.

Beyond their releases and their own analyses, developers could contribute in three further ways: by revising enterprise contracts to permit the statistical use of customer data, by releasing the aggregated data behind their own analyses for external research, and by providing staff to advise the methodological panel. Current practice on data deposits is inconsistent: some of the studies in \hyperref[tab:1]{Table~1} come with aggregated datasets, and others with a web visualization or no data at all. Under the standard, every release would be deposited in the coordinating body's registry.

Some developers have also begun to provide controlled access themselves. OpenAI's Economic Research Exchange \parencite{OpenAIEconomicResearchExchange2026}, for example, supports selected external researchers to study the economic effects of AI using OpenAI's tools and data, under specified arrangements for governance and review. The pilot Anthropic reported in August 2026, meanwhile, allowed teams at Stanford, the University of Oxford, and METR to design studies that Anthropic then ran via its privacy-preserving analysis tool on roughly 250,000 Claude.ai and Claude Code conversations from April and May 2026, with the researchers free to publish their findings and Anthropic releasing the aggregate data \parencite{Anthropic2026Independent}. These examples show that developer-supported external research can work, though in practice each leaves project selection and the terms of access to the developer. Even where a developer runs a program of its own, access on common terms, with researchers accredited and projects selected independently of the developer (Section~\ref{safeguarding-the-reliability-of-the-evidence-base}), would be preferable.

\subsection{The Role of Cloud Intermediaries}\label{the-role-of-cloud-intermediaries}

For the traffic they host, cloud intermediaries hold the customer relationship, and so may observe enterprise characteristics that the model developer does not, especially industry and firm size. These characteristics are useful extensions to public reporting as they can reveal the intensity of enterprise use in ways that existing surveys often miss.

Intermediaries should therefore report according to the elements set out in \hyperref[box:3]{Box~3}, adapted to their position. They often lack access to (or contractual permission to classify) the content of the chats or agentic workflows they host, in which case the task, work-status, and mode-of-use dimensions of the standard are out of reach. They can nevertheless report activity volumes (including traffic to hosted open-weight models, which no developer observes) and enterprise characteristics, using the same definitions as developers so that the two sets of figures are comparable. Such reporting would be especially valuable for enterprise deployments, which developers currently report on only in part.

\subsection{The Role of Governments, Universities, and Statistical Agencies}\label{the-role-of-governments-universities-and-statistical-agencies}

Governments, universities, and statistical agencies would provide the public legitimacy needed for developer-produced data to be trusted for policy purposes, and governments and statistical agencies would also provide legal authority. Universities would supply the independent researchers on the methodological panel and the accredited users of controlled research access. Statistical agencies would help to set the common definitions, units, coverage statements, and disclosure principles of the public standard, and could go on to host controlled research access.

The host role of \hyperref[tab:4]{Table~4} would be filled country by country, and each country would also need a national body to agree on data with developers (Section~\ref{the-role-of-international-organizations}). In the United States, the DOL's SI Workforce Hub is a natural place to agree on data sharing with developers, as \textcite{Manning2025} proposed before its launch. The Bureau of Labor Statistics, a statistical agency also within the DOL, could receive the data under a legal pledge of confidentiality and could maintain the reporting standard until an international body takes this on. Two bills introduced in the US Senate in 2025 and 2026 proposed that the Bureau run voluntary programs for collecting usage data \parencite{PREPAREAct2025,WorkforceTransparencyAct2026}, though neither specified activity totals, without which task shares cannot be combined across developers (Section~\ref{reporting-unit-and-activity-measures}). The US Census Bureau's Federal Statistical Research Data Centers (FSRDCs) could hold the linked data and run disclosure control.

In the United Kingdom, the corresponding bodies are the AI Economics Institute and the Secure Research Service (SRS) of the Office for National Statistics (ONS). The Institute is to build the data infrastructure and analytical capability needed to assess AI's economic effects, and to act as the focal point for engagement with academia, frontier AI firms, and analytical bodies \parencite{HMTreasuryDSIT2026}. It has agreed to a joint statement with Anthropic, Google, OpenAI, and Microsoft on collaboration in support of evidence-based policymaking, and is working with the ONS and HM Revenue and Customs to explore what data could be made available for research. The FSRDCs and the SRS each serve a single jurisdiction. Controlled aggregate access could also have an international host, and international organizations such as the OECD and the World Bank could coordinate across countries, including by supporting the distributed model where confidential data cannot cross borders (Section~\ref{forms-of-controlled-access}).

The type of access a potential host institution could offer depends on its legal and technical capabilities. Controlled aggregate access is the most straightforward option. To offer firm-level linkage, a host would need both legal authority to receive developers' data in a protected statistical environment and the means to match them to confidential records and apply disclosure controls to research outputs. In the United States, the Confidential Information Protection and Statistical Efficiency Act would govern such data if a statistical agency acquired them under a pledge of confidentiality for exclusively statistical purposes: they could then be used only for those purposes (44 U.S.C. \S~3572(b)).\nocite{CIPSEA2018} Whichever body receives developers' totals and user counts in confidence would need comparable legal protection for them.

Existing firm and household surveys should be adapted to complement usage data. The CPS should add regular modules on AI use, as \textcite{Manning2025} also recommends, since the individual-level series currently comes from the separate Real-Time Population Survey. That survey has asked respondents which of their occupation's work activities they do with AI \parencite{BickSchumacher2026}; the same question in the CPS would provide an outside benchmark for developers' task shares. The comparison would be closer if developers that know users' occupations also reported, for each occupation, the share of users who used AI for each activity.

Household surveys, in the United States and elsewhere, should also ask which AI services a respondent uses, so that the coordinating body can estimate how far the users of different services overlap. This would improve the proxy for adoption that user counts provide (Section~\ref{reporting-unit-and-activity-measures}), and the survey itself would give a direct measure to compare it with. Countries at different income levels should be included in such comparisons, since an adjustment that works in richer countries may not work in poorer ones.

Among firm surveys, the BTOS is already biweekly, and the Census Bureau should follow through on its September 2026 proposal to repeat the AI supplement, move two of its questions into the core questionnaire, and explore publishing supplement data more often than once a year, though less often than every two weeks \parencite{USCensusBTOS2026}. This would make the supplement a standing feature. The UK's BICS should broaden its coverage in the same direction. In all three surveys (the CPS, the BTOS, and the BICS), the priority should be questions on the mode of use, and on both the extensive margin (whether the technology is used) and the intensive margin (how much it is used).

These surveys would provide reference benchmarks for interpreting and validating platform data. They would also capture dimensions that are invisible in transcripts (such as workers' perceptions, organizational contexts, and strategic rationales) and cover use that no reporting platform observes (such as of open-weight systems), as well as the people and firms not using AI at all. Employer-side reporting, such as that envisaged by the proposed AI-Related Job Impacts Clarity Act \parencite{WarnerHawley2025}, would complement developer-produced usage statistics by capturing outcomes, including changes in employment that usage data cannot observe, though such reports would rest on employers' own attribution of those changes to AI (Section~\ref{where-usage-data-fits-in-the-evidence-base}).

Finally, holders of external data that are not confidential, such as job-posting aggregators and education statistics agencies, could help by publishing at the same activity, occupational, and regional levels as the usage releases. For instance, regional figures could be matched directly, as could figures by work activity or occupation where these are available in both datasets, subject only to any licensing requirements. However, since matching at the firm level requires firm identifiers, this would be done within the host institution's research environment and subject to its rules.

\subsection{The Role of International Organizations}\label{the-role-of-international-organizations}

International coordination already has a starting point. A coalition of intergovernmental organizations, including the World Bank Group, the IMF, and the OECD, and technology companies, including Anthropic, Google, Meta, Microsoft, OpenAI, and OpenRouter, is developing a Global AI Adoption Index, intended to give the first picture of AI adoption that is comparable across countries, using privacy-protected data from companies \parencite{LSE2026GlobalForum}. The initiative is to measure how widely consumers in each country have taken up AI and how heavily APIs are used there, and to set these measures beside indicators of each country's infrastructure, connectivity, labor market, and languages \parencite{GrowthLab2026}. A briefing note from the Development Data Partnership, labeled a work in progress, describes quarterly indicators by country and adds a measure of what the use is for: how consumers use AI, analyzed with sampling and a taxonomy harmonized across companies. It marks the API measures, including one of how developers and firms use APIs, as still to be confirmed \parencite{DDPBriefing}. The first indicators are due in June 2027, and state-level indicators for the United States are to launch alongside the global Index. However, it is still unclear from these descriptions whether work and non-work use will be distinguished, how the classifications will be validated, and to what extent and on what terms researchers will have access to the data.

While measuring adoption appears to be a common objective of the Index and the public reporting core, the Index's descriptions have yet to specify how adoption will be defined and measured. It may also come to cover part of what the core would report on the uses of AI. The framework set out here would go further by classifying those uses against a task taxonomy linked to occupations, reporting whether and how people use AI for work, validating both classifications, and giving researchers controlled access to more detailed data.

Adoption is spreading in the Global South \parencite{MicrosoftAIDiffusion2026Q2}, where AI raises somewhat different questions: populations are younger, there are typically much higher rates of informality, and employment structures are different. A framework built around advanced economies from the outset would struggle to accommodate these users later. The standard proposed here is exposed to this risk, since its reference taxonomy starts from US instruments. The ILO is revising ISCO-08, with adoption sought in 2028 in time for the 2030 round of population and housing censuses \parencite{ILO_TWG}, and the revision is an occasion to take up how the reference taxonomy should relate to ISCO groups and ESCO skills; an official ESCO--O*NET crosswalk exists but relates occupations rather than task statements \parencite{EC2022Crosswalk}.

The registry and the coordinating function could be carried by the partnership that is developing the Index. The standard, the reference classifiers, and decisions on the status of measures need to be held in one place, since a developer runs the same classifier on its traffic from every country. National bodies would still have a lasting role of their own. They would conduct the surveys underlying national adoption estimates and work with the host on linkage, given that confidential records generally cannot leave the country. Under their own legal protections, they could negotiate agreements with developers for more detailed data than the standard requires, such as breakdowns by region, industry, or firm size. National agreements should use the common definitions and classifiers to preserve comparability. National and international releases should be checked against each other so that together they do not reveal any one developer's figures. It is also important to note that three of the coordinating functions require independence from developers (receiving totals and user counts in confidence, deciding the status of measures, and organizing audits). This means that the intergovernmental members of the partnership would have to hold them, although the companies would be consulted on the design of the reference classifiers. These members would need legal protection for the figures they receive (Section~\ref{the-role-of-governments-universities-and-statistical-agencies}). National statistical laws may not cover an international organization, so the protection might have to come from its own rules and its agreements with developers.

The Development Data Partnership, which is facilitating the Index \parencite{LSE2026GlobalForum}, could also host controlled aggregate access internationally, though its current model would need to be widened. At present, staff of the international organizations in the Partnership submit project proposals and the companies that supply the data vet them \parencite{DevelopmentDataPartnership}. The access proposed here is for accredited outside researchers, with projects selected independently of the companies (Section~\ref{safeguarding-the-reliability-of-the-evidence-base}). Political follow-through could be pursued via international summits and the G20, which could incorporate the Delhi commitments into its Digital Economy Working Group, since voluntary commitments of this kind have a mixed record of implementation \parencite{wang2025voluntary}.

\subsection{Incentives and Obstacles}\label{incentives-and-obstacles}

Developers have shown that they are willing in principle to take part: the four reviewed here signed the Delhi commitments and are among the companies developing the Global AI Adoption Index. All four were also listed as supporters of the US Workforce Transparency Act when it was introduced in April 2026 (Section~\ref{the-role-of-governments-universities-and-statistical-agencies}); it proposed that developers could choose to submit aggregated usage data \parencite{WarnerBudd2026}. Two considerations favor their participation in a sustained reporting framework. First, developers can demonstrate their willingness to act responsibly by reporting voluntarily and, in doing so, help regulators design more targeted rules. Second, it is always difficult to assess a developer's account of how its platform is used when it comes from its own analysis alone; an account grounded in a common standard and independent checks will carry more weight.

How far that participation will go, and what resources developers will commit, is not yet known, and there are several reasons why developers may nonetheless be reluctant to take part. The first is that detailed reporting could reveal commercially valuable information to rivals. The standard is designed to limit this: developers would report their totals to the coordinating body in confidence, and only combined figures need be published, rounded or perturbed where necessary (Section~\ref{reporting-unit-and-activity-measures}). Rivals would still be able to see where a platform is growing and what it is used for from the indices and shares that stay public, though developers already publish shares of this kind. There is also a related concern around comparability, since figures on common definitions can be used to rank developers. In his proposal for a joint exercise, \textcite{Levine2026} would avoid measures that could make one model look worse than another.

A second obstacle is cost. Comparable usage data have many of the characteristics of a public good. Developers would benefit collectively from their availability, but each has little incentive to bear the cost of producing them alone. Nor are developers likely to agree to use a taxonomy designed by a competitor, which is why the standard would assign the design and maintenance of the reference classifiers to the coordinating body. While the benefits of shared data infrastructure are less certain and may take years to materialize, developers would face costs from the outset. These could be particularly burdensome for smaller or newer developers, since they too would have to run the reference classifiers, document their methods, and meet disclosure requirements. Such developers could begin with activity totals and active-user counts, which need no content classifier.

The third obstacle is contract revision (Section~\ref{obstacles-to-enterprise-reporting-and-linkage}), which faces the weakest incentive of all, since a developer gains little from reopening enterprise terms. A developer could instead ask customers when they sign or renew enterprise contracts whether it may use their data for statistical analysis in privacy-protected form, so that consent is in place without existing terms having to be reopened.

Participation in the framework would be voluntary, and these obstacles may prove too great for some developers. Governments could instead require reporting. \textcite{AnthropicPolicy2026}, for example, has proposed that AI developers, itself included, be required to report on how their systems are deployed and on the effects on workers. A requirement would also reach developers that choose not to take part, though only within one jurisdiction, and it could fix definitions in law before they have been validated. The standard could serve either arrangement.

\subsection{Safeguarding the Reliability of the Evidence Base}\label{safeguarding-the-reliability-of-the-evidence-base}

The concern with evidence produced by commercial actors is summarized by Campbell's law, which holds that the more a quantitative social indicator is used for social decision-making, the more it will be subject to ``corruption pressures'' \parencite[85]{Campbell1979}. If statistics reported by developers come to affect decisions about worker training, employer reporting obligations, or competition regulation, developers will have perverse incentives to influence those statistics through their methodological choices, including classification rules, sampling procedures, and the timing of publication.

Such influence need not be deliberate: developers could set out to shape the statistics, or their interests could inadvertently affect how the evidence is put together. \textcite{Lundh2017} find, for example, that drug and device studies sponsored by the manufacturer more often reach favorable conclusions than other studies. The risk, and the safeguard against it, differ across the three kinds of evidence that usage data yield: standardized public releases, analyses under controlled access, and developers' own analyses.

In the case of standardized public releases, developers would classify their own traffic, and so there is a question of how much discretion they have over the results. This is why they would use reference classifiers that the coordinating body designs and owns (or, where the prescribed model cannot be run, their prompt and schema), and would for the most part only use their own classifiers in their own analyses. Each release would also have to follow the coordinating body's sampling rules and appear on a fixed schedule after the end of the reference period, so there would be less scope for influence through sampling and timing. In addition, the framework should require documented change histories, along with independent audits of how each developer applies the classifiers, sampling rules, and evaluation code. As for whether a measure is validated or experimental, this decision should be left to the coordinating body (see Section~\ref{validation}).

Under controlled access, the risk lies in who chooses the projects. Existing developer programs leave project selection and the terms of access to the developer (Section~\ref{the-role-of-frontier-ai-developers}). Controlled research access should therefore be governed by bodies independent of the developers, which would provide greater oversight over project selection and the terms of access: host institutions that accredit researchers and review outputs, and a coordinating body that sets common terms, including for analyses that run inside a developer's systems.

Developers' own analyses are the third kind, and so far the main one: almost all analysis of the underlying usage records to date has come from the developers that hold them, or from researchers working with those developers. That work is valuable and should continue. As a safeguard, it would be helpful if developers labeled it as their own, distinct from the standardized releases, and provided a detailed description of the methods they use, with external review. Current developer practice provides only a partial model here. ATLAS, for instance, names the external academics who reviewed the study and includes a signed guest commentary from one of them \parencite{iscenko2026atlas}. Though it would be useful to see this practice more widely adopted, it should be acknowledged that the developer retains control over the selection of reviewers, so that naming them reduces dependence on internal analysis but does not remove it.

Two further safeguards apply to all three kinds of evidence. The first is to keep funding apart from review. Given the evidence on sponsorship above, one option is to pool developer contributions with public funding. The Health Effects Institute, an air pollution research body, does this: it is, as a rule, funded jointly by the US Environmental Protection Agency and the motor vehicle industry. Its Research Committee and Review Committee each assess projects independently of the funders and of the other committee \parencite{HEI}. Under the framework proposed here, the methodological panel and the auditors should likewise answer to the coordinating body, and not to any funder.

The second is a wider evidence base. Usage data cannot replace data collected from statistically robust probability samples in household and enterprise surveys, such as those conducted by national statistical agencies, and should not become the sole means of measuring AI adoption. There is also a need for governments to continue their investment in household and enterprise surveys (Section~\ref{the-role-of-governments-universities-and-statistical-agencies}), both as independent sources of evidence and as a means of checking claims derived from developer data.

\section{Conclusion}\label{conclusion}

We have reviewed the analyses of usage data published by Anthropic, OpenAI, Microsoft, and Google, and proposed a two-tier framework for making such data more useful for labor market research. While the analyses show what people use AI for in more detail and at a larger scale than surveys can, their figures cannot yet be compared directly or combined across developers, and several of the questions put to them cannot be answered from usage records alone.

Problems of comparability and unreported activity could largely be addressed via standardized reporting across developers, built on common definitions and reference classifiers, and via reporting by cloud intermediaries on hosted traffic that model developers cannot observe in detail, though no standard reaches platforms whose developers do not report. A single developer could already publish regular releases based on the proposed standard, on its own definitions, but cross-platform comparability requires collective agreement. While consistent units, documented methods, and experimental labels make the extent of the measurement problems visible, a reporting standard can only contain them: progress on them requires further research and external data. The classifiers used to distinguish work from non-work activity and to infer users' occupations, for example, have so far been validated only by the developers that created them, and a single transcript often reveals neither. A developer can make progress alone (for example, by surveying its users), but figures that are comparable and independently checked require common validation data, independent review, and controlled research access. The standard's coverage would also need to be dynamic, as technological change will affect what it is important to monitor, and would extend to agentic workflows as the methods for measuring them mature.

Much could already be done at the national level, since quarterly releases using a documented template need not await agreement on common definitions and reference classifiers. The partnership developing the Global AI Adoption Index provides an opportunity to reach this agreement, with the proposed framework identifying the data needed for the Index to serve labor market research. Work on subnational statistics and on the three forms of controlled access (controlled aggregate access, firm-level linkage, and in-house execution) could proceed alongside this where statistical capacity and contracts allow.

Since usage data provide no information on people and firms that do not use AI, or on usage that no reporting platform observes, surveys are needed to cover both. Also, assessing how representative a platform's users are of the workforce requires separately collected population data. Usage data should therefore be seen as a complement to surveys and official statistics rather than a replacement for them, and much of their value will come from comparing them with public data, such as job postings and official statistics, and confidential data, such as payroll and administrative records. For many developing countries, comparable national statistics on AI use would in themselves be a considerable advance. Although voluntary, the Delhi commitments, due at the Geneva summit scheduled for June 2027, provide a starting point together with the Index.

\begingroup
\singlespacing
\raggedright
\printbibliography[heading=bibintoc]
\endgroup
\end{document}